\pdfoutput=1
\documentclass[aps,pre,reprint,superscriptaddress,amsmath,amssymb,floatfix]{revtex4-2}
\usepackage{bm}
\usepackage{graphicx}
\usepackage{xcolor}
\usepackage{hyperref}
\hypersetup{
    colorlinks,
    linkcolor={red!50!black},
    citecolor={blue!50!black},
    urlcolor={blue!80!black}
}
\newcommand{\br}{\mathbf{r}}
\newcommand{\bu}{\hat{\mathbf{u}}}
\newcommand{\bR}{\bm{\mathcal{R}}}

\newif\ifmarked
\markedfalse
\newcommand{\edit}[1]{#1}
\newcommand{\rev}[1]{#1}
\renewenvironment{revised}{}{}

\makeatletter
\def\doauthor#1#2#3{%
  \ignorespaces#1\unskip\@listcomma
  \begingroup
   #3%
  \@if@empty{#2}{\endgroup{}{}}{\endgroup{\comma@space}{}\fm@dispatch#2\fm@end}%
  \space \@listand
}%
\def\fm@dispatch#1#2\fm@end{\ifx\@join#1\def\fm@next{\fm@twofn#2}\else\def\fm@next{\frontmatter@footnote{#1#2}}\fi\fm@next}%
\def\fm@twofn#1#2#3{\@if@empty{#2}{}{\fm@dispatch#2\fm@end\comma@space}\frontmatter@footnote{#3}}%
\makeatother
\begin{document}

\title{Noise-enhanced spreading of a helical swimmer under stochastic resetting}

\author{Amir Shee}
\thanks{These authors contributed equally to this work.}
\email{amir.shee@uvm.edu}
\affiliation{Department of Physics, University of Vermont, Burlington, Vermont 05405, USA} 

\author{Anweshika Pattanayak}
\thanks{These authors contributed equally to this work.}
\affiliation{Department of Theoretical Physics, Tata Institute of Fundamental Research, Mumbai 400005, India}

\author{P. S. Pal}
\email{pspal@kias.re.kr}
\affiliation{School of Computational Sciences, Korea Institute for Advanced Study, Seoul 02455, Korea}

\date{\today}

\begin{abstract}
Chiral microswimmers such as sperm cells, magnetotactic bacteria and magnetically driven colloids move along helices in three dimensions, and their motion is repeatedly interrupted and restarted. We study the steady-state spread of a torque-driven active particle whose position and heading are reset at random times. We find that the reset heading determines whether rotational noise enlarges or reduces the spread. When the heading is reset perpendicular to the torque axis, the particle circles in a plane. Weak rotational noise tilts the heading out of this plane, and its axial component, which does not precess, carries the particle along the torque axis. The spread is therefore largest at an intermediate noise level. This maximum requires a precession frequency above $0.644$ times the resetting rate, a lower threshold than in two dimensions, and a reset heading more than about $59^\circ$ from the torque axis. Resetting the position only partially increases the spread and, beyond a threshold rescaling factor, removes the maximum. The excess kurtosis peaks at intermediate noise over a wider range of reset headings than the spread, even without torque. Exact results agree with Langevin simulations and provide experimentally testable signatures for chiral swimmers under optical or feedback-controlled resetting.
\end{abstract}

\maketitle

\section{Introduction}
\label{sec:intro}

An active Brownian particle (ABP) propels at fixed speed along an orientation that diffuses on the unit sphere~\cite{Romanczuk2012,Marchetti2013,Bechinger2016}.
A constant torque makes the orientation precess about a fixed axis~\cite{Wittkowski2012,Pattanayak2024}.
Without noise the trajectory is a helix whose radius and pitch are fixed by the projection of the heading on the torque axis; it reduces to a circle for a transverse heading and to a straight line for an aligned one.
Many microswimmers move along such helical paths in bulk fluid~\cite{Jennings1901,Friedrich2009}.
Sperm swim along helices and steer chemotactically by modulating the curvature and torsion of their path~\cite{Friedrich2007,Jikeli2015}.
\textit{Chlamydomonas} exploits its body rotation to steer toward light~\cite{Bennett2015}, and magnetotactic bacteria follow rotating magnetic fields~\cite{Erglis2007}.
Synthetic examples include bottom-heavy Janus colloids, whose helical axis is set by gravity~\cite{Campbell2017}, and magnetically driven helical propellers~\cite{Ghosh2009,Zhang2009,Klumpp2019}.
Precession leaves the alignment of the heading with the torque axis unchanged, whereas rotational noise alters this alignment and erases the memory of the initial heading.
In two dimensions the heading remains perpendicular to the torque axis, fixing their relative alignment. Chirality thus generates circular paths~\cite{van-Teeffelen2008,Kummel2013,Lowen2016,Sevilla2016} and gives rise to distinct collective and transport phenomena~\cite{LiebchenLevis2022,Caprini2024vortices}.
Exact moments~\cite{Pattanayak2024} and intermediate scattering functions~\cite{Kurzthaler2017,Rusch2024} characterize the free dynamics of chiral swimmers, yet tumbling, chemotactic turns, and trap-based protocols repeatedly interrupt and restart their motion.

Stochastic resetting models such restarts by returning a trajectory to a prescribed state at random times~\cite{Evans2011,Evans2020}, and it also provides a control strategy for active particles, with applications to target search~\cite{Evans2011,Evans2020,Sar2023} and spatial exploration~\cite{OlsenLowenCaprini2026}.
For active particles, the interplay of resetting and persistence produces nonequilibrium steady states and first-passage properties that depend on the persistence time~\cite{Scacchi2018,Kumar2020,Santra2020,Abdoli2021,Baouche2024,Baouche2025,Shee2025,BoyerMajumdar2024,Ghosh2026aniso}.
For a chiral ABP in two dimensions, resetting of position and orientation makes the steady-state mean-squared displacement (MSD) nonmonotonic in rotational diffusion when the angular velocity exceeds the resetting rate~\cite{Shee2026Steering}, and strategic reorientations can optimize the spreading of chiral active particles~\cite{Olsen2024}.
In three dimensions the reset heading introduces an additional parameter: its alignment $u_{0z}$ with the torque axis, which determines the magnitude of the component undergoing precession. To our knowledge, its role has not been determined exactly. Three dimensions also open a mechanism absent in two: rotational noise transfers part of the heading into its axial component, which does not precess. We show that this lowers the torque required for noise-enhanced spreading from $\omega/r>1$ in two dimensions to $\omega/r>0.644$, and restricts the effect to reset headings more than about $59^\circ$ from the torque axis. The reset position is also idealized, because complete resetting returns the particle exactly to its starting point.
A trap of finite stiffness acting for a finite time instead pulls the particle only part of the way back, rescaling its mean position by a fixed factor.
Such partial resets, studied earlier as multiplicative collapses in growth--collapse processes, for example population collapses caused by disasters~\cite{Boxma2006,Eliazar2004}, have been solved exactly for passive diffusion~\cite{TalFriedman2022,DiBello2023,Biroli2024}, where they amplify the steady-state variance; to our knowledge, they have not yet been realized experimentally.

For a torque axis fixed in the laboratory frame, set by gravity or an applied field~\cite{Campbell2017,Erglis2007,Ghosh2009,Zhang2009}, the alignment can be tuned by imposing the heading at each reset independently of that axis~\cite{Baraban2012,Lozano2016,Bregulla2014,Haeufle2016,Khadka2018}.
In gravitactic and magnetotactic swimmers the field also exerts an aligning torque on the heading; the present model neglects this torque (Sec.~\ref{sec:conclusions}). For swimmers whose torque is fixed in the body frame~\cite{Wittkowski2012}, rotational noise reorients the precession axis as well, so this axis stays fixed in the laboratory only when an external field or feedback sets it.
Biological swimmers reorient abruptly, as in the U-turn of magnetotactic bacteria under field reversal~\cite{Esquivel1986} and the sharp turn of sea-urchin sperm in a chemoattractant gradient~\cite{Jikeli2015,Alvarez2014}. \edit{Stochastic orientational resets, which reassign the heading of an active Brownian particle without resetting its position, have been realized experimentally and used to emulate microbial run-and-tumble and tactic motion~\cite{Kundu2026}.}
Complete positional resetting has been realized experimentally for passive colloids using optical traps, with finite return times and a finite spread in reset positions~\cite{Tal-Friedman2020,Besga2020,Faisant2021,Goerlich2025,VatashRoichman2025}.
Simultaneous resetting of a swimmer's position and heading has not yet been realized experimentally, although optical traps and field- or feedback-controlled steering provide the necessary ingredients.
For a swimmer released repeatedly from a loading point, as in delivery or search~\cite{Nelson2010,Benichou2011,Volpe2017}, the steady-state spread about that point characterizes the region it explores.
Without torque, rotational noise shortens the persistence time and thereby reduces this spread. 
We ask whether a torque, combined with a suitable reset protocol, can reverse this trend, and how the protocol shapes the deviation of the position distribution from a Gaussian.
Such non-Gaussian statistics have been measured for Janus particles without resetting~\cite{Zheng2013}.

\begin{figure*}
\centering
\includegraphics[width=\textwidth]{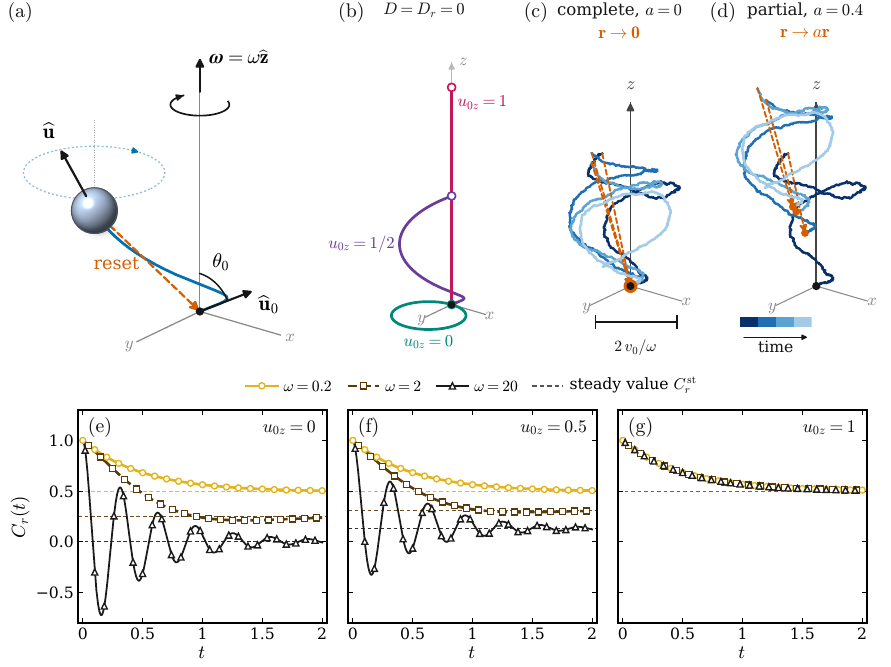}
\caption{Active particle under torque and stochastic resetting.
(a) Model schematic: the particle propels along $\bu$, precesses under $\bm{\omega}=\omega\hat{\mathbf{z}}$, and resets to the origin with orientation $\bu_0$, whose polar angle $\theta_0$ sets $u_{0z}=\cos\theta_0$.
(b) Deterministic paths over one turn for $u_{0z}=0$, $1/2$, and $1$, with $D=D_r=0$ and $v_0=\omega=1$; the gray line is the torque ($z$) axis.
(c),(d) Representative trajectories under complete ($a=0$, $\br\to\mathbf{0}$) and partial ($a=0.4$, $\br\to a\br$) positional resetting, using the same noise and reset times; $v_0=\omega=1$, $D=0.002$, $D_r=0.012$, $r=0.1$, and $u_{0z}=1/2$.
The shading from dark to light blue marks the successive segments between resets, in time order (one key, below (c) and (d), serves both panels).
Orange dashed arrows mark reset jumps and orange dots the landing points (for $a=0$ every reset lands on the origin); the single scale bar below (c) and (d) has length $2v_0/\omega$ in both panels.
(e)--(g) Orientation autocorrelation $C_r(t)$ at $r=1$ and $D_r=0.5$, for $u_{0z}=0$, $0.5$, and $1$, respectively.
Curves are Eq.~\eqref{eq:Cor_reset_full} for $\omega=0.2$, $2$, and $20$, below, equal to, and above $r+2D_r$; dashed horizontal lines are the steady-state values $C_r^{\rm st}$, Eq.~\eqref{eq:Cor_reset_ss}.
For $u_{0z}=1$ in (g) the torque drops out, so the three values of $\omega$ collapse onto the single curve of Eq.~\eqref{eq:C_aligned}, which relaxes to $r/(r+2D_r)=1/2$.
Symbols are Langevin simulations of Eq.~\eqref{eq:du} with resetting.}
\label{fig1}
\end{figure*}

Here we consider an ABP with self-propulsion speed $v_0$, translational diffusion coefficient $D$, and rotational diffusion coefficient $D_r$, whose heading precesses at angular velocity $\omega$ about the torque axis $\hat{\mathbf{z}}$.
At rate $r$ its position is reset to the origin and its orientation to a fixed unit vector $\bu_0$, with alignment $u_{0z}=\bu_0\cdot\hat{\mathbf{z}}$ [Fig.~\ref{fig1}(a)].
Under partial resetting each event instead rescales the position, $\br\to a\br$ with $0\le a<1$~\cite{TalFriedman2022}, $a$ being the rescaling factor, while the orientation is still reset completely to $\bu_0$, so the orientational statistics coincide with those of complete resetting.
Moment equations generated from the Fokker--Planck operator~\cite{Shee2020,ChaudhuriDhar2021,SheeChaudhuri2022,Pattanayak2024,Pattanayak2026trap} close under both resetting protocols, giving the orientation autocorrelation and the MSD in closed form and the excess kurtosis from a finite linear system.

We find that a torque can make rotational noise enhance the spread, provided the reset heading is sufficiently transverse to the torque axis and the precession is fast compared with resetting; both thresholds are obtained exactly.
Partial resetting increases the mean displacement and the variance, yet differs from complete resetting at a lower rate, because the orientation is still fully reset.
Above a threshold value of the rescaling factor $a$ the noise-induced maximum of the MSD disappears, and as $a\to1$ the distribution approaches a Gaussian.
Under resetting, the steady-state excess kurtosis, measured relative to a Gaussian with the same mean and covariance~\cite{Pattanayak2025}, is nonmonotonic over a wider range of reset headings than the spread, even without torque.
These results rest on the orientation autocorrelation, whose axial component does not precess while its transverse component does, and agree with Langevin simulations.

The paper is organized as follows.
Section~\ref{sec:model} defines the dynamics and the moment equations.
Section~\ref{sec:corr} gives the orientation autocorrelation.
Section~\ref{sec:msd} gives the steady-state MSD under complete resetting and the condition for a nonmonotonic dependence on $D_r$.
Section~\ref{sec:partial} extends these results to partial positional resetting.
Section~\ref{sec:kurtosis} analyzes the excess kurtosis under complete and partial resetting and collects the nonmonotonic regimes in a phase diagram.
Section~\ref{sec:conclusions} summarizes the results and discusses experimental realizations. Appendices~\ref{app:angles}--\ref{app:partial} contain the derivations, and Appendix~\ref{app:posdist} describes the steady-state position distributions.

\section{Model}
\label{sec:model}

The active particle is described by its position $\br(t)$ and unit orientation $\bu(t)$.
It self-propels at speed $v_0$ along $\bu$ and diffuses with translational diffusion coefficient $D$,
\begin{equation}
d\br(t)=v_0\bu\,dt+\sqrt{2D}\,d\bm{B}(t),
\label{eq:eom_r}
\end{equation}
where $\bm{B}$ is a Wiener process with $\langle dB_i\,dB_j\rangle=\delta_{ij}\,dt$.
A constant torque, fixed in the laboratory frame, rotates the heading at an angular velocity $\bm{\omega}=\omega\hat{\mathbf{z}}$; the rotation is overdamped, so $\omega$ is proportional to the torque and serves as its measure.
Together with rotational diffusion of coefficient $D_r$, the precession gives the It\^{o} equations for the polar and azimuthal angles, derived in Appendix~\ref{app:angles},
\begin{align}
d\theta&=\frac{D_r}{\tan\theta}\,dt+\sqrt{2D_r}\,dW_{\theta},
\label{eq:theta}\\
d\phi&=\omega\,dt+\frac{\sqrt{2D_r}}{\sin\theta}\,dW_{\phi},
\label{eq:phi}
\end{align}
where $W_\theta$ and $W_\phi$ are Wiener processes, independent of each other and of $\bm{B}$.
The equivalent Cartesian It\^{o} equation on the sphere is
\begin{equation}
d\bu=(\bm{\omega}\times\bu)\,dt-2D_r\bu\,dt+\sqrt{2D_r}\,(\mathbb{I}-\bu\bu)\cdot d\bm{W}.
\label{eq:du}
\end{equation}
Equations~\eqref{eq:theta} and \eqref{eq:phi} are singular at $\theta=0,\pi$, so trajectories that start at, or pass near, a pole are not reliably sampled by a direct angular discretization.
All simulations therefore integrate Eq.~\eqref{eq:du}, using an exact rotation by $\omega\,dt$ about $\hat{\mathbf{z}}$ for the torque and a geodesic step on the sphere for the rotational noise, which keeps $|\bu|=1$ and has no polar singularity.

Resetting events form a Poisson process of rate $r$.
At each event the complete-resetting protocol is
\begin{equation}
(\br,\bu)\to(\mathbf{0},\bu_0),
\label{eq:reset}
\end{equation}
where the choice of the origin (initial position) as the reset position involves no loss of generality.
By rotational symmetry about $\hat{\mathbf{z}}$ we choose $\bu_0=(\sqrt{1-u_{0z}^{2}},0,u_{0z})$, with $u_{0z}=\bu_0\cdot\hat{\mathbf{z}}=\cos\theta_0$. 
The reflection $z\to-z$ leaves the precession unchanged and maps $u_{0z}\to-u_{0z}$, and all observables considered here are invariant under it, so we restrict to $0\le u_{0z}\le1$.
Without noise, the path between resets is a circle for $u_{0z}=0$, a helix for $0<u_{0z}<1$, and a straight run along the torque axis for $u_{0z}=1$ [Fig.~\ref{fig1}(b)]; Fig.~\ref{fig1}(c) shows a noisy helical trajectory under the protocol of Eq.~\eqref{eq:reset}.

In the absence of resetting, the probability density $P(\br,\bu,t)$ obeys
\begin{equation}
\partial_t P=D\nabla^{2}P+D_r\bR^{2}P-v_0\bu\cdot\nabla P-\bm{\omega}\cdot\bR P,
\label{eq:fpe}
\end{equation}
where $\bR=\bu\times\nabla_{\bu}$ is the rotation operator and $\bR_z=\hat{\mathbf{z}}\cdot\bR$.
For an observable $\psi(\br,\bu)$, let $\langle\psi(t)\rangle$ denote its average without resetting, starting from $(\mathbf{0},\bu_0)$, with Laplace transform $\langle\psi\rangle_s=\int_0^\infty dt\,e^{-st}\langle\psi(t)\rangle$ and initial value $\langle\psi\rangle_0=\psi(\mathbf{0},\bu_0)$.
Equation~\eqref{eq:fpe} then gives
\begin{align}
-\langle\psi\rangle_0+s\langle\psi\rangle_s
&=v_0\langle\bu\cdot\nabla\psi\rangle_s+D\langle\nabla^{2}\psi\rangle_s\nonumber\\
&\quad+D_r\langle\bR^{2}\psi\rangle_s+\omega\langle \bR_z\psi\rangle_s.
\label{eq:moment}
\end{align}
Under complete resetting, the average obeys the renewal relation
\begin{equation}
\langle\psi(t)\rangle_r=e^{-rt}\langle\psi(t)\rangle+r\int_0^t dt'\,e^{-rt'}\langle\psi(t')\rangle,
\label{eq:renewal}
\end{equation}
whose long-time limit is the average without resetting weighted by the exponential distribution \rev{$re^{-r\tau}$ of the age $\tau$, the time elapsed since the most recent reset},
\begin{equation}
\langle\psi\rangle_r^{\rm st}=r\,\langle\psi\rangle_s\big|_{s=r}.
\label{eq:fvt}
\end{equation}
Equations~\eqref{eq:renewal} and \eqref{eq:fvt} require every reset to return the particle to the same state, which erases all memory of the trajectory before the reset; partial resetting, which retains part of the position, is treated in Sec.~\ref{sec:partial}.

\section{Orientation autocorrelation}
\label{sec:corr}

The orientation correlation $C(t)=\langle\bu(t)\cdot\bu_0\rangle$ measures how strongly the particle retains its initial heading  in the absence of resetting. We denote the corresponding correlation under resetting by $C_r(t)$.
The result without resetting, derived in Appendix~\ref{app:corr}, is
\begin{equation}
C(t)=e^{-2D_r t}\Big[u_{0z}^{2}+(1-u_{0z}^{2})\cos(\omega t)\Big].
\label{eq:C_free}
\end{equation}
Substituting Eq.~\eqref{eq:C_free} into the renewal relation~\eqref{eq:renewal} gives
\begin{align}
C_r(t)
&=e^{-\lambda t}\Big[u_{0z}^{2}+(1-u_{0z}^{2})\cos(\omega t)\Big]
+\frac{r u_{0z}^{2}}{\lambda}\big(1-e^{-\lambda t}\big)
\nonumber\\
&\quad
+r(1-u_{0z}^{2})\,
\frac{e^{-\lambda t}\big[-\lambda\cos(\omega t)+\omega\sin(\omega t)\big]+\lambda}{\lambda^{2}+\omega^{2}},
\label{eq:Cor_reset_full}
\end{align}
where $\lambda=r+2D_r$ is the rate at which resetting and rotational diffusion together erase the memory of $\bu_0$.
The correlation relaxes to the steady-state value
\begin{equation}
C_r^{\rm st}
=\frac{r}{\lambda}\,u_{0z}^{2}
+\frac{r\lambda}{\lambda^{2}+\omega^{2}}\,(1-u_{0z}^{2}),
\label{eq:Cor_reset_ss}
\end{equation}
which also follows from Eq.~\eqref{eq:fvt}. When the initial orientation is aligned with the torque axis, i.e., $u_{0z}=1$, the orientation correlation is independent of the torque, with and without resetting. This follows from the fact that precession leaves the heading's axial component unchanged and only this component contributes to its projection onto the initial orientation. Resetting to the same axial heading preserves this torque independence, for which
\begin{equation}
C_r(t)=e^{-\lambda t}+\frac{r}{\lambda}\big(1-e^{-\lambda t}\big),
\qquad
C_r^{\rm st}=\frac{r}{r+2D_r}.
\label{eq:C_aligned}
\end{equation}

Figures~\ref{fig1}(e)--(g) compare Eq.~\eqref{eq:Cor_reset_full} with Langevin simulations at $r=1$ and $D_r=0.5$, for $\omega$ below, equal to, and above $\lambda=2$.
For all three alignments the Langevin simulations agree with Eq.~\eqref{eq:Cor_reset_full}, resolving both the damped oscillations at frequency $\omega$ for $\omega\gtrsim\lambda$ and the independence of $C_r(t)$ from $\omega$ at $u_{0z}=1$.

The plateau $C_r^{\rm st}=\bu_0\cdot\langle\bu\rangle_r^{\rm st}$, with $\langle\bu\rangle_r^{\rm st}$ the \rev{steady-state} mean orientation, is the memory of the reset heading averaged over the time since the last reset.
Rotational noise reduces its axial part by the factor $r/\lambda$, while precession further suppresses its transverse part by $\lambda^{2}/(\lambda^{2}+\omega^{2})$.
For $\omega\gg\lambda$ only the axial projection survives, $C_r^{\rm st}\to u_{0z}^{2}r/\lambda$.

Under partial positional resetting (Sec.~\ref{sec:partial}), in which each reset retains a fraction $a$ of the displacement, $C_r(t)$ and $C_r^{\rm st}$ are independent of $a$, because the orientation evolves independently of the position.

\begin{figure*}
\centering
\includegraphics[width=\textwidth]{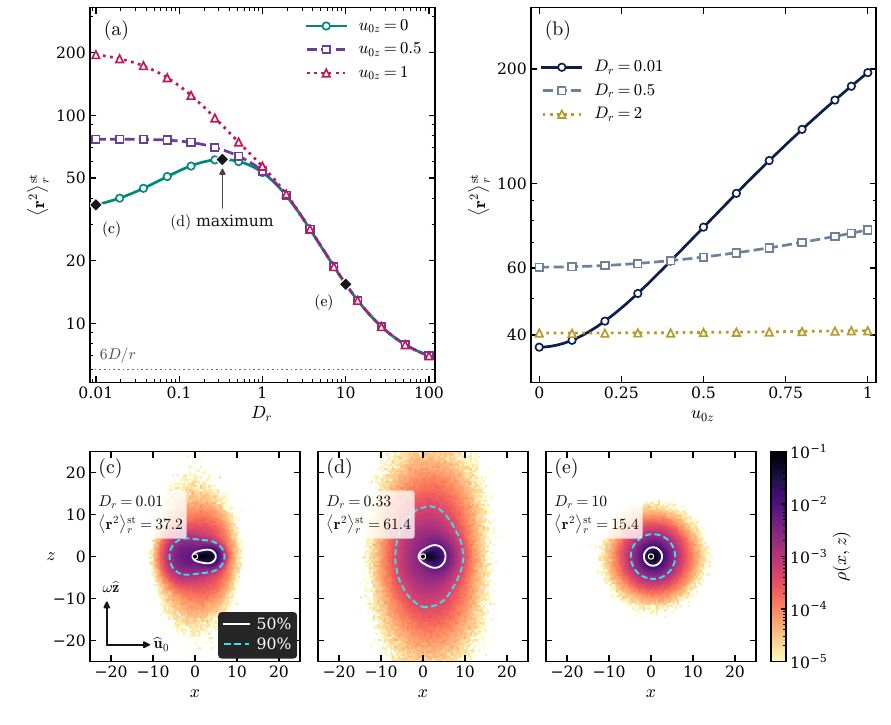}
\caption{Steady-state MSD and position distribution under complete resetting at $r=1$, $\omega=2.5$, $D=1$, and $v_0=10$.
Curves are Eq.~\eqref{eq:MSD_st}.
(a) Dependence on $D_r$ for $u_{0z}=0$, $0.5$, and $1$ (colors as for the alignments in Fig.~\ref{fig1}(b)); the dotted line is the large-$D_r$ limit $6D/r$, and diamonds mark the parameters of (c)--(e), the second at the maximum of the $u_{0z}=0$ curve ($D_r=0.331$).
(b) Dependence on $u_{0z}$ for $D_r=0.01$, $0.5$, and $2$.
Symbols are Langevin simulations of Eqs.~\eqref{eq:eom_r} and \eqref{eq:du} with resetting, integrated as described in Sec.~\ref{sec:model} and time-averaged in the steady state.
(c)--(e) Side view $\rho(x,z)=\int dy\,P(\br)$ at $u_{0z}=0$ for $D_r=0.01$, $0.33$ (at the maximum), and $10$, on a common logarithmic color scale; the vertical axis is the torque axis $\omega\hat{\mathbf{z}}$ and the reset heading is $\bu_0=\hat{\mathbf{x}}$ (arrows in (c)).
The dot marks the reset point, the origin.
Solid white and dashed cyan contours enclose $50\%$ and $90\%$ of the probability.
Histograms of $2\times10^{6}$ independent steady-state samples (Appendix~\ref{app:posdist}) in the window $|x|,|z|\le25$; white regions have $\rho<10^{-5}$.}
\label{fig:msd}
\end{figure*}

\section[Steady-state MSD]{\rev{Steady-state} MSD}
\label{sec:msd}

Under complete resetting the steady-state moment hierarchy of Appendix~\ref{app:msd} gives the MSD
\begin{equation}
\begin{split}
\langle\br^{2}\rangle_r^{\rm st}
&=\frac{6D}{r}
+\frac{2v_0^{2}}{r}
\left[
\frac{S_{zz}}{\lambda}
+\frac{(1-S_{zz})\,\lambda}{\lambda^{2}+\omega^{2}}
\right],
\\
S_{zz}&=\frac{2D_r+r u_{0z}^{2}}{r+6D_r},
\label{eq:MSD_st}
\end{split}
\end{equation}
with $\lambda=r+2D_r$.
The first term is the passive (thermal) contribution, the steady-state variance of translational diffusion with resetting to the origin.
The second, active term splits into an axial and a transverse part, weighted by the steady-state orientational fractions \rev{$S_{\alpha\alpha}=\langle u_\alpha^{2}\rangle_r^{\rm st}$ (no summation)} [derived in Appendix~\ref{app:corr}, Eq.~\eqref{eq:Szz}] and $1-S_{zz}=\langle u_x^{2}+u_y^{2}\rangle_r^{\rm st}=S_{xx}+S_{yy}$, so the reset alignment enters only through $S_{zz}$.
Each weight multiplies the time over which that heading component keeps pointing away from the reset point.
The axial component persists for $1/\lambda$, whereas precession rotates the transverse component and shortens its persistence to $\lambda/(\lambda^{2}+\omega^{2})$ [Eqs.~\eqref{eq:ru} and \eqref{eq:msd_from_ru}].

Without torque the axial and transverse parts carry the same persistence $1/\lambda$ and combine into
\begin{equation}
\langle\br^{2}\rangle_r^{\rm st}
=\frac{6D}{r}+\frac{2v_0^{2}}{r\lambda},
\label{eq:msd_notorque}
\end{equation}
which is independent of $u_{0z}$ and decreases with $D_r$.
For $\omega\to\infty$ the transverse part averages out, leaving
\begin{equation}
\langle\br^{2}\rangle_r^{\rm st}
\to
\frac{6D}{r}+\frac{2v_0^{2}S_{zz}}{r\lambda}.
\label{eq:msd_fastw}
\end{equation}
The remaining limits, including the deterministic case $D=D_r=0$, are given in Appendix~\ref{app:msd} and Fig.~\ref{fig:msd_appendix}.

Without torque, rotational noise only shortens the persistence time and therefore decreases the spread, Eq.~\eqref{eq:msd_notorque}. A torque can reverse this trend, so that weak noise increases the spread.
The initial slope $\partial_{D_r}\langle\br^{2}\rangle_r^{\rm st}\big|_{D_r=0}$ is positive if and only if
\begin{equation}
u_{0z}<u_{0z}^{\star}
=\sqrt{\frac{\omega^{4}+2\omega^{2}r^{2}-r^{4}}{4\omega^{4}+6\omega^{2}r^{2}}},
\label{eq:ustar}
\end{equation}
which requires $\omega/r>1/\sqrt{1+\sqrt{2}}\approx0.644$.
Since the active term vanishes as $D_r\to\infty$, a positive initial slope implies a maximum at intermediate rotational noise.
We verified numerically, for $0.05\le\omega/r\le30$ and $0\le u_{0z}\le1$, that this maximum is unique and that the MSD decreases monotonically with $D_r$ for $u_{0z}\ge u_{0z}^{\star}$ (Fig.~\ref{fig:msd}).
For $\omega/r<0.644$, the MSD decreases with $D_r$ for every alignment; in two dimensions this monotonic regime extends up to $\omega/r=1$~\cite{Shee2026Steering}.

For a transverse reset the noiseless particle moves on a circle of finite radius.
Weak rotational noise shortens the axial persistence time $1/\lambda$, but for a transverse reset it also raises the axial weight $S_{zz}$ toward its isotropic value $1/3$.
It further dephases the circular motion, which lengthens the transverse persistence time $\lambda/(\lambda^{2}+\omega^{2})$ when $\omega>\lambda$.

At strong torque only the axial term $2v_0^{2}S_{zz}/(r\lambda)$ survives.
Rotational noise then raises the axial weight faster than it shortens the persistence only for $u_{0z}<1/2$, the limit of $u_{0z}^{\star}$ as $\omega/r\to\infty$.

Figure~\ref{fig:msd} shows Eq.~\eqref{eq:MSD_st} at $r=1$, $\omega=2.5$, $D=1$, and $v_0=10$, together with Langevin simulations.
For a transverse reset, $u_{0z}=0$, the MSD has a maximum at $D_r=0.331$, $1.83$ times its $D_r\to0$ value [Fig.~\ref{fig:msd}(a)].
Near the threshold, at $u_{0z}=0.5$, the maximum exceeds the $D_r\to0$ value by only \edit{$0.17\%$}, and for a reset along the torque axis the MSD decreases monotonically.
At fixed noise the MSD increases with $u_{0z}$, because the axial component of the heading persists longer than the precessing transverse one [Fig.~\ref{fig:msd}(b)].
Between $u_{0z}=0$ and $1$ it changes by a factor of $5.3$ at $D_r=0.01$, whereas at $D_r=2$ it is almost independent of $u_{0z}$ because rotational diffusion erases the reset heading before the next reset.
The weak- and moderate-noise curves therefore cross: moderate noise gives the larger spread for transverse resets, and weak noise for nearly aligned ones.
Figures~\ref{fig:msd}(c)--\ref{fig:msd}(e) show the steady-state position distribution at $u_{0z}=0$ below, near, and above the maximum.
At weak noise it is a flat disk in the plane of the circular motion, near the maximum it extends along the torque axis, and at strong noise it becomes compact and nearly isotropic.
The noise-induced enhancement therefore comes from motion along the torque axis, and rotational noise, which for a colloid of radius $R$ scales as $D_r\propto R^{-3}$~\cite{Bechinger2016}, can enlarge the spread.

\begin{revised}
In experiments the heading imposed at a reset will scatter about its target.
Equation~\eqref{eq:MSD_st} depends on the reset heading only through $u_{0z}^{2}$, and linearly.
If the heading at each reset is drawn independently from a distribution $p(\bu_0)$, the steady state is the mixture of the fixed-heading steady states, and Eq.~\eqref{eq:MSD_st} holds exactly with $u_{0z}^{2}$ replaced by $\overline{u_{0z}^{2}}=\int d\bu_0\,p(\bu_0)\,u_{0z}^{2}$.
The maximum then requires $\overline{u_{0z}^{2}}<u_{0z}^{\star2}$.
For a von Mises--Fisher distribution of concentration $\kappa$ about a transverse heading, $\overline{u_{0z}^{2}}=(\coth\kappa-1/\kappa)/\kappa$, and at $\omega/r=2.5$ the maximum survives for $\kappa>2.16$, a broad spread of headings.
An isotropic reset heading, $\overline{u_{0z}^{2}}=1/3$, never produces a maximum, consistent with Sec.~\ref{sec:partial}.
This mixture argument applies to the MSD under complete resetting; the squared mean under partial resetting and the fourth moment depend on $p(\bu_0)$ beyond $\overline{u_{0z}^{2}}$.
\end{revised}

\begin{figure*}
\centering
\includegraphics[width=\textwidth]{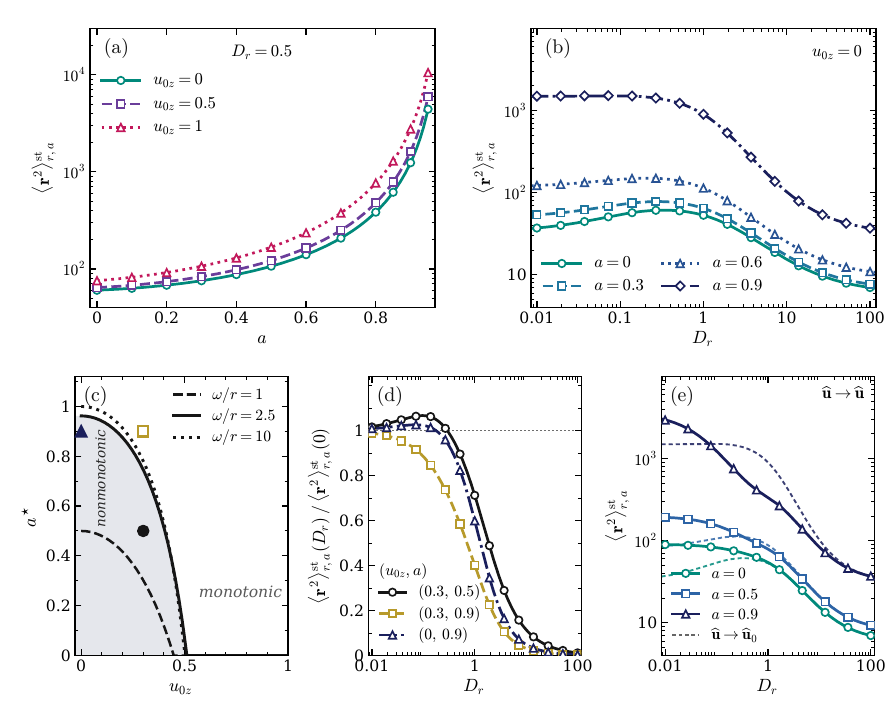}
\caption{Steady-state MSD under partial resetting $(\br,\bu)\to(a\br,\bu_0)$, Eq.~\eqref{eq:partial}, and, in (e), under position-only resetting $(\br,\bu)\to(a\br,\bu)$.
(a),(b) Parameters of Fig.~\ref{fig:msd}, $r=1$, $\omega=2.5$, $D=1$, and $v_0=10$; curves are Eqs.~\eqref{eq:mean_partial}, \eqref{eq:MSD_partial_compact}, and \eqref{eq:mean_r0}.
(a) Dependence on $a$ at $D_r=0.5$ for $u_{0z}=0$, $0.5$, and $1$ (colors as in Fig.~\ref{fig1}(b)); the MSD grows monotonically with $a$ and diverges as $(1-a)^{-2}$ when $a\to1^-$.
(b) Dependence on $D_r$ at $u_{0z}=0$ for $a=0$, $0.3$, $0.6$, and $0.9$; $a=0$ is the $u_{0z}=0$ curve of Fig.~\ref{fig:msd}(a).
Increasing $a$ raises the curves and weakens the maximum; here $a^{\star}\approx0.96$, so $a=0.9$ retains only a weak maximum.
(c) Analytic boundary $a^{\star}(u_{0z})$, Eq.~\eqref{eq:astar}, which does not depend on $D$ or $v_0$, for $\omega/r=1$, $2.5$, and $10$.
Below a curve the steady-state MSD, Eq.~\eqref{eq:scaling_partial}, has a maximum as a function of $D_r$; above it, and wherever the curve sits at zero ($u_{0z}\ge u_{0z}^{\star}$), it decreases monotonically.
The shaded region is the nonmonotonic regime for $\omega/r=2.5$.
Symbols mark the cases of (d): filled symbols lie below $a^{\star}$ and open symbols above it.
(d) MSD normalized by its $D_r\to0$ value at $D=0$, $r=1$, $\omega=2.5$, and $v_0=10$; curves are Eq.~\eqref{eq:scaling_partial}.
The two cases below the boundary in (c) keep the maximum, and the case above it has none.
(e) Position-only resetting at the parameters of (a),(b), for $a=0$, $0.5$, and $0.9$: solid curves are Eq.~\eqref{eq:MSD_noorient}, which decreases monotonically with $D_r$; thin dashed curves repeat Eq.~\eqref{eq:MSD_partial_compact} at $u_{0z}=0$ and the same $a$, where resetting the heading produces the maximum.
Symbols are Langevin simulations, time-averaged in the steady state.}
\label{fig:partial}
\end{figure*}

\section{Partial positional resetting}
\label{sec:partial}

Complete resetting returns the particle exactly to its initial state.
In optical-trap realizations the return is produced by switching on a confining potential for a finite duration~\cite{Tal-Friedman2020,Besga2020,Faisant2021}: for an overdamped particle in a harmonic trap of stiffness $\kappa$, a trapping interval $\tau$ reduces the displacement by the factor $e^{-\kappa\tau/\zeta}$, with $\zeta$ the translational friction coefficient, while thermal fluctuations add a random contribution to the final position.
A minimal model of this incomplete return rescales the position by a constant factor $a$ at every reset~\cite{TalFriedman2022,DiBello2023,Biroli2024}.
For passive diffusion a steady state survives for any $a<1$, with a variance enhanced by $1/(1-a^{2})$~\cite{TalFriedman2022}.
For an active particle, position and orientation need not be reset together: a swimmer that is only partly pulled back can still be re-aligned completely, for instance by an external field or by feedback on its heading.
We therefore consider
\begin{equation}
(\br,\bu)\to(a\br,\bu_0),
\qquad 0\le a<1,
\label{eq:partial}
\end{equation}
in which the orientation is reset completely and only the position is contracted; $a=0$ is complete resetting.
Figure~\ref{fig1}(d) shows the trajectory of Fig.~\ref{fig1}(c), with the same noise and reset times, at $a=0.4$.
At $a=1$ no steady state exists, and the steady-state moments diverge as $a\to1^-$.

The reset balance of Appendix~\ref{app:partial} gives the steady-state moments
\begin{align}
\langle\br\rangle_{r,a}^{\rm st}
&=\frac{1}{1-a}\,\langle\br\rangle_{r,0}^{\rm st},
\label{eq:mean_partial}\\
\langle\br^{2}\rangle_{r,a}^{\rm st}
&=\frac{\langle\br^{2}\rangle_{r,0}^{\rm st}}{1-a^{2}}
+\frac{2a}{1+a}\,\big|\langle\br\rangle_{r,a}^{\rm st}\big|^{2},
\label{eq:MSD_partial_compact}\\
\sigma_{r,a}^{2}
&\equiv
\langle\br^{2}\rangle_{r,a}^{\rm st}
-\big|\langle\br\rangle_{r,a}^{\rm st}\big|^{2}
=\frac{\sigma_{r,0}^{2}}{1-a^{2}},
\label{eq:var_partial}
\end{align}
where $\langle\br^{2}\rangle_{r,0}^{\rm st}$ is Eq.~\eqref{eq:MSD_st} and
\begin{equation}
\big|\langle\br\rangle_{r,0}^{\rm st}\big|^{2}
=v_0^{2}\left[
\frac{u_{0z}^{2}}{\lambda^{2}}
+\frac{1-u_{0z}^{2}}{\lambda^{2}+\omega^{2}}
\right].
\label{eq:mean_r0}
\end{equation}
Although Eq.~\eqref{eq:fvt} does not apply, the two factors follow from a renewal decomposition.
Iterating Eq.~\eqref{eq:partial} backwards in time writes the steady-state position as $\br=\sum_{n\ge0}a^{n}\bm{\Delta}_{n}$,  where $\bm{\Delta}_{n}$ is the displacement accumulated during the $n$th inter-reset interval before the present.
Because every reset restores $\bu_0$ and the intervals are exponential with rate $r$, the $\bm{\Delta}_{n}$ are independent and each is distributed as the steady state position under complete resetting.
Their common mean therefore adds coherently, $\sum_n a^{n}=1/(1-a)$, and their variances add incoherently, $\sum_n a^{2n}=1/(1-a^{2})$, which gives Eqs.~\eqref{eq:mean_partial} and \eqref{eq:var_partial}.
\rev{The vector $\bm{\Delta}_0$ is accumulated over the time since the last reset and $\bm{\Delta}_{n\ge1}$ over complete inter-reset intervals; for Poisson resetting both durations are exponential with rate $r$, so all $\bm{\Delta}_n$ have the same law.
The decomposition fixes the whole distribution: its characteristic function is $\prod_{n\ge0}\hat{P}_{r,0}(a^{n}\mathbf{k})$, with $\hat{P}_{r,0}$ that of complete resetting, so every cumulant tensor of order $n$ equals its complete-resetting value multiplied by $1/(1-a^{n})$.
Equations~\eqref{eq:mean_partial} and \eqref{eq:var_partial} are the cases $n=1$ and $2$, and the fourth moment under partial resetting (Sec.~\ref{sec:kurtosis}) follows from the first four cumulants under complete resetting.}

The passive contribution $6D/[r(1-a^{2})]$ equals the passive result for complete resetting at the reduced rate $r(1-a^{2})$.
The active part does not obey that mapping, because $\lambda$ and $r+6D_r$ still contain the bare rate: the orientation is fully reset.
Partial positional resetting is therefore not equivalent to complete resetting at a renormalized rate.

Writing $x=D_r/r$, $\alpha=\omega/r$, and $k=a/(1-a)$, the active MSD at $D=0$ is
\begin{equation}
\langle\br^{2}\rangle_{r,a}^{\rm st}
=\frac{2v_0^{2}}{r^{2}(1-a^{2})}
\Big[F(x;\alpha,u_{0z})+k\,\Lambda(x;\alpha,u_{0z})\Big],
\label{eq:scaling_partial}
\end{equation}
with
\begin{align}
F(x;\alpha,u_{0z})&=\frac{\alpha^{2}(u_{0z}^{2}+2x)+(2x+1)^{2}(6x+1)}
{\big[\alpha^{2}+(2x+1)^{2}\big](2x+1)(6x+1)},\nonumber\\
\Lambda(x;\alpha,u_{0z})&=\frac{u_{0z}^{2}}{(1+2x)^{2}}
+\frac{1-u_{0z}^{2}}{(1+2x)^{2}+\alpha^{2}}.\nonumber
\end{align}
The term $k\Lambda$ is the squared-mean contribution $2a|\langle\br\rangle_{r,a}^{\rm st}|^{2}/(1+a)$ of Eq.~\eqref{eq:MSD_partial_compact}.
It decreases with $x$ for every $(\alpha,u_{0z})$, and its weight $k$ diverges as $a\to1^-$; partial resetting thus introduces an additional contribution that decreases monotonically with rotational noise and can suppress the maximum of $F$ [Figs.~\ref{fig:partial}(a) and \ref{fig:partial}(b)].
The maximum of $F+k\Lambda$ survives only for $k<k^{\star}$, or
\begin{equation}
a<a^{\star}(\alpha,u_{0z})=\frac{k^{\star}}{1+k^{\star}},
\qquad
k^{\star}=\max_{x>0}\frac{\partial_x F}{-\partial_x\Lambda},
\label{eq:astar}
\end{equation}
and $a^{\star}=0$ when $\partial_x F\le 0$ for all $x>0$: monotonic regime of Sec.~\ref{sec:msd}.
\rev{Over the range $0.05\le\alpha\le30$ we find that $F$ decreases monotonically in $x$ whenever $u_{0z}\ge u_{0z}^{\star}$, so $a^{\star}$ vanishes exactly there.}
Since the passive part is independent of $D_r$ and the active part scales as $v_0^{2}$, $a^{\star}$ does not depend on $D$ or $v_0$.

Figure~\ref{fig:partial}(c) shows the boundary.
For transverse resets at $\omega/r=2.5$ the maximum survives up to $a^{\star}\approx0.96$, so the maximum is lost only when a reset retains almost the entire displacement.
The boundary falls steeply as the reset heading tilts toward the torque axis, to $a^{\star}\approx0.75$ at $u_{0z}=0.3$, for two reasons: a more aligned reset leaves less room for noise to raise the axial weight $S_{zz}$, which weakens the enhancement, and it produces a larger mean displacement along the torque axis, where precession does not average it out, so that the squared-mean term $k\Lambda$ is larger and decreases faster with $D_r$.

The boundary vanishes at $u_{0z}=u_{0z}^{\star}$, where the weak-noise slope $\partial_xF|_{x=0}$ changes sign: for more aligned resets noise cannot raise the axial weight enough to enhance the spread even under complete resetting, so there is no maximum for partial resetting to suppress.
Setting $\partial_xF|_{x=0}=0$ gives
\begin{equation}
u_{0z}^{\star2}=\frac{(\alpha^{2}+1)^{2}-2}{2\alpha^{2}(2\alpha^{2}+3)},
\label{eq:u0zstar}
\end{equation}
which is largest at $\alpha=\sqrt{2+\sqrt{7}}\approx2.16$, where $u_{0z}^{\star}\approx0.511$.
The maximum, and hence its suppression by partial resetting, therefore exists only for reset headings more than $\arccos0.511\approx59^\circ$ from the torque axis.
Langevin simulations confirm both the amplification and the boundary.
At the parameters of Fig.~\ref{fig:msd} they agree with Eq.~\eqref{eq:MSD_partial_compact} [Figs.~\ref{fig:partial}(a) and \ref{fig:partial}(b)], and $\sigma_{r,a}^{2}(1-a^{2})$ is independent of $a$ for $0\le a\le0.95$, as Eq.~\eqref{eq:var_partial} predicts for a sum of independent excursions.
At $D=0$ the maximum near $D_r\approx0.1$ persists for $(u_{0z},a)=(0.3,0.5)$ and $(0,0.9)$, which lie below $a^{\star}$, and is absent for $(0.3,0.9)$, which lies above it [Fig.~\ref{fig:partial}(d)].

Resetting the heading is essential for the nonmonotonic behavior in MSD.
If only the position is partially reset, $(\br,\bu)\to(a\br,\bu)$, the torque merely precesses $\bu$ about $\hat{\mathbf{z}}$ and rotational noise randomizes it, so for $D_r>0$ the heading is uniformly distributed on the sphere and the mean displacement vanishes.
Since the heading survives each reset, successive excursions are correlated, and the position is no longer a sum of independent excursions.
The moments nevertheless close, because the propulsion is linear in $\bu$.
The position--heading correlation $\langle r_iu_j\rangle$ is generated by propulsion with the isotropic weight $\langle u_iu_j\rangle=\delta_{ij}/3$, rotated about $\hat{\mathbf{z}}$ by the torque, and decays at the rate $\gamma=2D_r+r(1-a)$.
The steady-state balance gives the MSD under this protocol,
\begin{equation}
\langle\br^{2}\rangle_{r,a}^{\rm st}
=\frac{1}{r(1-a^{2})}\left[6D+2v_0^{2}\left(\frac{1}{3\gamma}+\frac{2}{3}\,\frac{\gamma}{\gamma^{2}+\omega^{2}}\right)\right].
\label{eq:MSD_noorient}
\end{equation}
Rotational noise still dephases the circling, so the transverse memory grows with $\gamma$ for $\gamma<\omega$, but the axial share is fixed at $\langle u_z^{2}\rangle=1/3$: noise can no longer raise it above its isotropic value, and the loss of axial memory always dominates.
The active term decreases monotonically with the decay rate $\gamma$, which grows with $D_r$, so the MSD decreases monotonically with rotational noise for every $\omega$, $r$, and $a$.
At $a=0$ the heading at a reset is already uniformly distributed, so Eq.~\eqref{eq:MSD_noorient} reduces to Eq.~\eqref{eq:MSD_st} averaged over isotropic $\bu_0$, that is, evaluated at $u_{0z}^{2}=1/3$.
Consistently, $u_{0z}=1/\sqrt{3}\approx0.577$ lies outside the nonmonotonic window $u_{0z}<u_{0z}^{\star}\le0.511$.
Langevin simulations at the parameters of Fig.~\ref{fig:msd}, for $a=0$, $0.5$, and $0.9$ over $10^{-2}\le D_r\le10^{2}$, agree with Eq.~\eqref{eq:MSD_noorient} [Fig.~\ref{fig:partial}(e)].
The noise-induced maximum therefore requires the reset to impose a heading; restoring the position alone is not enough.

\section{Excess kurtosis}
\label{sec:kurtosis}

The steady-state displacement distribution under resetting generally deviates from a Gaussian; it also has unequal variances along and across the torque axis and, under partial resetting, a mean displaced from the origin.
\edit{We therefore measure} its departure from Gaussian statistics with the same mean $\bm{m}=\langle\br\rangle$ and covariance $\mathsf{C}=\langle\delta\br\,\otimes\delta\br\rangle$, with $\delta\br=\br-\bm{m}$, through the steady-state excess kurtosis
\begin{equation}
\begin{split}
\mathcal{K}^{\rm st}&=\frac{\langle\br^{4}\rangle_r^{\rm st}}{\mu_4}-1,\\
\mu_4&=({\rm tr}\,\mathsf{C})^{2}+2\,{\rm tr}\,\mathsf{C}^{2}+2|\bm{m}|^{2}\,{\rm tr}\,\mathsf{C}+4\,\bm{m}\cdot\mathsf{C}\cdot\bm{m}+|\bm{m}|^{4},
\end{split}
\label{eq:kurtosis}
\end{equation}
where all averages are taken in the steady state and $\mu_4$ is the value of $\langle\br^{4}\rangle$ for the corresponding reference Gaussian.
The excess kurtosis vanishes for any Gaussian, displaced or anisotropic.
For a centered isotropic distribution $\mu_4=\tfrac53\langle\br^{2}\rangle^{2}$, and $\mathcal{K}^{\rm st}$ reduces to the usual excess kurtosis of the three-dimensional displacement, $\tfrac35\langle\br^{4}\rangle/\langle\br^{2}\rangle^{2}-1$~\cite{Pattanayak2025}.
In terms of raw moments, $\mu_4=\langle\br^{2}\rangle^{2}+2\,{\rm tr}\,\langle\br\otimes\br\rangle^{2}-2|\langle\br\rangle|^{4}$.

\begin{revised}
The measure $\mathcal{K}^{\rm st}$ is built from the scalar $|\br|^{4}$ and is not invariant under anisotropic rescaling of the coordinates.
When the mean is large compared with the spread, $\mu_4$ is dominated by $|\bm{m}|^{4}$, which dilutes the non-Gaussian part of the fluctuations $\delta\br$.
As an affine-invariant alternative we also evaluate Mardia's multivariate kurtosis~\cite{Mardia1970}, normalized as
\begin{equation}
\mathcal{K}_{\rm M}^{\rm st}=\frac{1}{15}\big\langle(\delta\br\cdot\mathsf{C}^{-1}\cdot\delta\br)^{2}\big\rangle-1,
\label{eq:mardia}
\end{equation}
which vanishes for any Gaussian and coincides with $\mathcal{K}^{\rm st}$ for a centered isotropic distribution.
It weights the fluctuations along each principal axis by the inverse variance along that axis.
Both measures follow from the same moments of degree at most four.
The conclusions for the MSD do not depend on this choice, whereas the boundaries of the nonmonotonic regimes of the excess kurtosis partly do (Secs.~\ref{sec:kurt_partial} and \ref{sec:nonmono}).
\end{revised}

Applying the steady state moment equation to $\psi=\br^{4}$ gives
\begin{equation}
r\langle\br^{4}\rangle_r^{\rm st}
=4v_0\,\langle \br^{2}\,(\br\cdot\bu)\rangle_r^{\rm st}+20D\,\langle\br^{2}\rangle_r^{\rm st}.
\label{eq:r4_identity}
\end{equation}
The mixed moment $\langle\br^{2}(\br\cdot\bu)\rangle_r^{\rm st}$ couples to all position--orientation moments of total degree at most four in $(\br,\bu)$.
This set is closed under the moment generator (Eq.~\eqref{eq:moment}) and the reset rule, and the resulting linear system is solved numerically (Appendix~\ref{app:partial}).

\subsection{Complete resetting}

\begin{figure*}
\centering
\includegraphics[width=\textwidth]{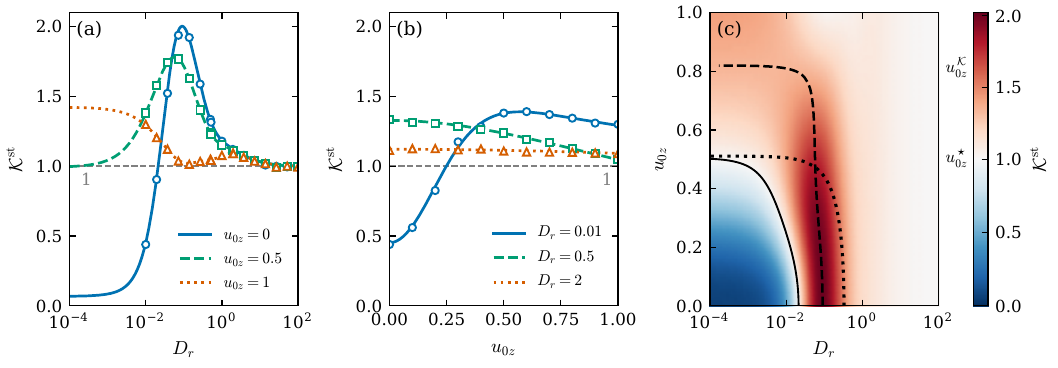}
\caption{Excess kurtosis $\mathcal{K}^{\rm st}$, Eq.~\eqref{eq:kurtosis}, under complete resetting at the parameters of Fig.~\ref{fig:msd}: $r=1$, $\omega=2.5$, $D=1$, and $v_0=10$.
Curves and the map are the steady-state moment hierarchy (Appendix~\ref{app:partial}).
Symbols are Langevin simulations.
(a) Dependence on $D_r$ for $u_{0z}=0$, $0.5$, and $1$; the gray line is the passive value $1$.
(b) Dependence on $u_{0z}$ for $D_r=0.01$, $0.5$, and $2$.
(c) Map of $\mathcal{K}^{\rm st}(D_r,u_{0z})$; the color scale is centered at $1$ (solid contour).
The dashed line is the maximum of $\mathcal{K}^{\rm st}$ in $D_r$; the dotted line is the maximum of the MSD, Eq.~\eqref{eq:MSD_st}.}
\label{fig:kurtosis_complete}
\end{figure*}

The solution is exact but has no compact closed form; we therefore give closed-form limits and present the general behavior graphically. We have chosen the following three limits that \edit{produce} closed forms.
In the absence of activity $v_0=0$,
\begin{equation}
\langle\br^{4}\rangle_r^{\rm st}=\frac{120 D^{2}}{r^{2}},
\qquad
\mathcal{K}^{\rm st}=1.
\label{eq:r4_passive}
\end{equation}
The passive steady state is leptokurtic, with $\mathcal{K}^{\rm st}=1$ independent of $D$ and $r$.
For a noiseless achiral active particle, $D=D_r=\omega=0$ the heading stays at $\bu_0$ and the motion between resets is ballistic, $\br(t)=v_0\bu_0 t$, 
\begin{equation}
\langle\br^{4}\rangle_r^{\rm st}=\frac{24 v_0^{4}}{r^{4}},
\qquad
\mathcal{K}^{\rm st}=\frac{7}{5},
\label{eq:r4_ballistic}
\end{equation}
independent of $v_0$, $r$, and $u_{0z}$.
When the reset heading is aligned with the torque axis, $u_{0z}=1$, precession leaves it unchanged, and for $D_r=0$ rotational noise does not alter it either.
The particle then self-propels in a straight line along $\hat{\mathbf{z}}$, superimposed with translational diffusion, independently of $\omega$.
Averaging the fourth power of the displacement over the exponential distribution of the time since the most recent reset, and using the corresponding mean and covariance in Eq.~\eqref{eq:kurtosis}, yields
\begin{equation}
\mathcal{K}^{\rm st}\big|_{D_r=0,\,u_{0z}=1}
=\frac{24+120\epsilon+120\epsilon^{2}}{10+40\epsilon+60\epsilon^{2}}-1,
\qquad
\epsilon=\frac{rD}{v_0^{2}},
\label{eq:K_straight}
\end{equation}
where $\epsilon$ compares the diffusive and ballistic displacements accumulated between resets.
The excess kurtosis equals the ballistic value $7/5$ at $\epsilon=0$, rises to a maximum $\mathcal{K}^{\rm st}\approx1.59$ at $\epsilon=(\sqrt{11}-1)/10\approx0.23$, and decays to the passive value $1$ as $\epsilon\to\infty$ [Eqs.~\eqref{eq:r4_ballistic} and \eqref{eq:r4_passive}].

\edit{For weak rotational noise, the excess kurtosis at $u_{0z}=1$ acquires a linear correction (Appendix~\ref{app:partial}),
\begin{equation}
\begin{split}
\mathcal{K}^{\rm st}\big|_{u_{0z}=1}
&=\mathcal{K}^{\rm st}\big|_{D_r=0,\,u_{0z}=1}
-\frac{16}{25}\,\frac{D_r}{r}\,
\\&
\times\frac{P(\epsilon,\rev{\nu})}{\big[1+(\omega/r)^{2}\big]^{3}\big(1+4\epsilon+6\epsilon^{2}\big)^{2}}
+O(D_r^{2}),
\end{split}
\label{eq:K_straight_Dr}
\end{equation}
with
\begin{align*}
P(\epsilon,\rev{\nu})={}&\big(27+120\epsilon+360\epsilon^{2}+450\epsilon^{3}\big)\rev{\nu}^{6}
\\&+\big(78+370\epsilon+1150\epsilon^{2}+1350\epsilon^{3}\big)\rev{\nu}^{4}
\\&+\big(60+270\epsilon+930\epsilon^{2}+1050\epsilon^{3}\big)\rev{\nu}^{2}
\\&-\big(11+60\epsilon-20\epsilon^{2}-150\epsilon^{3}\big).
\end{align*}
\rev{and $\nu=\omega/r$.}
Although the leading term is independent of $\omega$, the torque enters at first order in $D_r$: rotational noise tilts the heading off the torque axis, and precession rotates the resulting transverse displacements.
Without torque and for $\epsilon\to0$, the slope is positive, $\mathcal{K}^{\rm st}\simeq\tfrac75+\tfrac{176}{25}D_r/r$.
For $\omega\gg r$, the slope is negative for every $\epsilon$, because precession averages the transverse excursions out and noise then only shortens the axial runs.
For $\epsilon\to0$ the slope changes sign at $\omega/r\simeq0.39$, the positive root of \rev{$P(0,\nu)$}.}

The values $\mathcal{K}^{\rm st}=1$ and $7/5$ follow from averaging over the exponentially distributed time $\rev{\tau}$ since the last reset, $\mathcal{K}^{\rm st}=\langle \rev{\tau}^{2}\rangle/\langle \rev{\tau}\rangle^{2}-1$ for passive Brownian motion and $\mathcal{K}^{\rm st}=\langle \rev{\tau}^{4}\rangle/(3\langle \rev{\tau}^{2}\rangle^{2}-2\langle \rev{\tau}\rangle^{4})-1$ for ballistic self-propulsion. A positive $\mathcal{K}^{\rm st}$ arises from a mixture of recently reset particles, which reside near the origin, and particles whose last reset occurred much earlier and which therefore propagated far away from it. In a displacement histogram this mixture appears as a sharp central peak with heavy tails.

Beyond the closed-form limits, Fig.~\ref{fig:kurtosis_complete} shows $\mathcal{K}^{\rm st}$ at the parameters of Fig.~\ref{fig:msd}.
At large $D_r$ propulsion acts as additional white noise, and $\mathcal{K}^{\rm st}$ approaches the passive value $1$ for every alignment.
\edit{At $u_{0z}=1$, it starts from the value in Eq.~\eqref{eq:K_straight} at small $D_r$ and, after a shallow dip that follows from the negative slope in Eq.~\eqref{eq:K_straight_Dr} at $\omega/r=2.5$, decays to $1$ [Fig.~\ref{fig:kurtosis_complete}(a)].}
For more transverse resets $\mathcal{K}^{\rm st}$ is small at weak rotational noise.
A torque-driven heading sweeps a circle of radius $v_0/\omega$, which bounds the excursions; in the limit $D=D_r=0$, $u_{0z}=0$ one finds $\mathcal{K}^{\rm st}=(7r^{2}-2\omega^{2})/(5r^{2}+14\omega^{2})$, which is negative for $\omega/r>\sqrt{7/2}$: the bounded circling motion is platykurtic.

At intermediate $D_r$, $\mathcal{K}^{\rm st}$ passes through a pronounced maximum [Fig.~\ref{fig:kurtosis_complete}(a)], reflecting the coexistence of excursions with distinct durations and spatial extent. For a transverse reset, short excursions, $\rev{\tau}\ll D_r^{-1}$, retain orientational memory and remain close to \edit{the} deterministic circular trajectory whose spatial extent is set by $v_0/\omega$. Longer excursions, $\rev{\tau}\gg D_r^{-1}$, \edit{lose} this memory and enter into a diffusive regime in which MSD grows linearly with $\rev{\tau}$.
At weak noise nearly all excursions remain close to the precession circle, whereas strong noise destroys this confinement.
At intermediate noise a small but appreciable fraction of excursions extends far beyond the circle, producing a concentrated core with a heavy tail and hence the maximum of $\mathcal{K}^{\rm st}$.
For $D_r\gg r$, every excursion is diffusive and $\mathcal{K}^{\rm st}\to1$. The fourth moment is dominated by the excursions with the largest $\rev{\tau}$, so the escape from the circle raises $\langle\br^{4}\rangle_r^{\rm st}$ at rotational noise too weak to affect $\langle\br^{2}\rangle_r^{\rm st}$.
The excess kurtosis maximum therefore lies at smaller $D_r$ than the maximum of the steady-state MSD [dashed and dotted lines in Fig.~\ref{fig:kurtosis_complete}(c)].

The MSD is nonmonotonic only if the noise-induced increase of the axial weight $S_{zz}$ outweighs the decrease of the axial persistence time $1/\lambda$.
This balance sets the threshold $u_{0z}^{\star}$ of Eq.~\eqref{eq:ustar}.
The excess kurtosis instead responds to the rare excursions that escape the circle, and its maximum exceeds the $D_r\to0$ value for $u_{0z}<u_{0z}^{\mathcal{K}}\approx0.82$ [Fig.~\ref{fig:kurtosis_complete}(c)], where $u_{0z}^{\mathcal{K}}$, obtained from the moment hierarchy, is the largest alignment for which $\mathcal{K}^{\rm st}$ reaches a maximum at finite $D_r$.
The excess kurtosis therefore carries information beyond the MSD: it is nonmonotonic in $D_r$ for reset alignments at which the MSD decreases monotonically.
Unlike $u_{0z}^{\star}$, which is independent of $D$ and $v_0$, the threshold $u_{0z}^{\mathcal{K}}$ depends weakly on $D/v_0^{2}$ (Fig.~\ref{fig:phase} below).
The dependence on alignment is strongest at weak rotational noise and reverses sign as noise increases [Fig.~\ref{fig:kurtosis_complete}(b)]: at $D_r=0.01$ transverse resets give the smallest excess kurtosis, because the circling bounds the excursions, whereas at $D_r=0.5$ they give the largest, because escaping excursions are then most frequent; for $D_r\gtrsim r$ the curves become nearly flat in $u_{0z}$.

\begin{figure*}
\centering
\includegraphics[width=\textwidth]{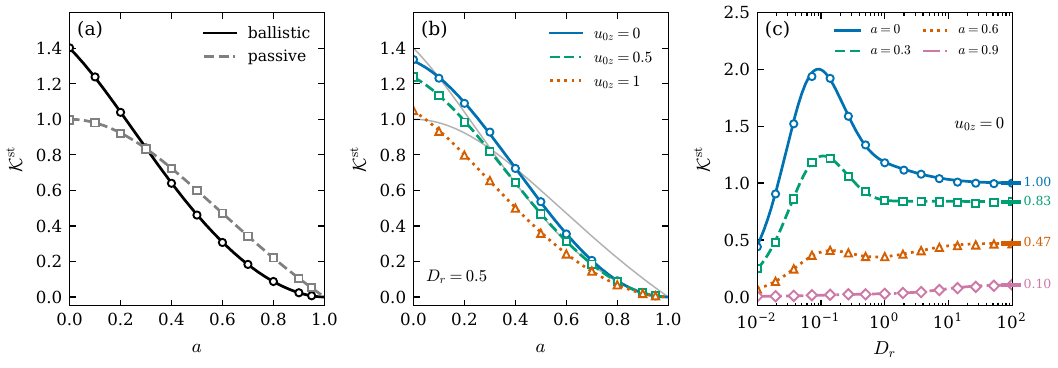}
\caption{Excess kurtosis $\mathcal{K}^{\rm st}$ under partial resetting $(\br,\bu)\to(a\br,\bu_0)$.
(a) Closed forms: ballistic, Eq.~\eqref{eq:K_ballistic_partial} (solid), and passive, Eq.~\eqref{eq:K_passive_partial} (dashed).
Symbols are Langevin simulations at $r=1$.
(b) Active particle at $D_r=0.5$ for $u_{0z}=0$, $0.5$, and $1$, with $r=1$, $\omega=2.5$, $D=1$, and $v_0=10$, as in Fig.~\ref{fig:partial}(a); thin gray curves are the limits of (a).
(c) Dependence on $D_r$ at $u_{0z}=0$ for $a=0$, $0.3$, $0.6$, and $0.9$, as in Fig.~\ref{fig:partial}(b); right-axis marks are the large-$D_r$ limits, Eq.~\eqref{eq:K_passive_partial}.
Curves are the steady-state moment hierarchy; symbols are Langevin simulations.}
\label{fig:kurtosis_partial}
\end{figure*}

\subsection{Partial resetting}
\label{sec:kurt_partial}

Under partial resetting a reset rescales $\br^{4}$ by $a^{4}$ instead of setting it to zero, so the steady-state balance for $\psi=\br^{4}$ (Appendix~\ref{app:partial}) gives
\begin{equation}
\langle\br^{4}\rangle_{r,a}^{\rm st}
=\frac{4v_0\,\langle \br^{2}\,(\br\cdot\bu)\rangle_{r,a}^{\rm st}+20D\,\langle\br^{2}\rangle_{r,a}^{\rm st}}{r(1-a^{4})},
\label{eq:r4_partial}
\end{equation}
which reduces to Eq.~\eqref{eq:r4_identity} at $a=0$.

In general the mixed moment $\langle\br^{2}(\br\cdot\bu)\rangle_{r,a}^{\rm st}$ requires the full hierarchy, but in two limits Eq.~\eqref{eq:r4_partial} closes without it.
In the first limit, $v_0=0$, the mixed-moment term in Eq.~\eqref{eq:r4_partial} vanishes, the distribution is centered and isotropic with $\langle\br^{2}\rangle_{r,a}^{\rm st}=6D/[r(1-a^{2})]$, so
\begin{equation}
\langle\br^{4}\rangle_{r,a}^{\rm st}
=\frac{120 D^{2}}{r^{2}(1-a^{2})^{2}(1+a^{2})},
\qquad
\mathcal{K}^{\rm st}=\frac{1-a^{2}}{1+a^{2}},
\label{eq:K_passive_partial}
\end{equation}
independent of $D$ and $r$.
The excess kurtosis equals $1$ at $a=0$ and decreases to $0$ as $a\to1^{-}$, while the MSD diverges.

In the second limit, $D=D_r=\omega=0$, the heading is frozen at $\bu_0$ and the motion is one-dimensional along that axis.
The moments of $s=\br\cdot\bu_0$ then follow from the recursion $\langle s^{n}\rangle_{r,a}^{\rm st}=n v_0\langle s^{n-1}\rangle_{r,a}^{\rm st}/[r(1-a^{n})]$ (Appendix~\ref{app:partial}), which gives
\begin{align}
\langle\br^{2}\rangle_{r,a}^{\rm st}
&=\frac{2v_0^{2}}{r^{2}(1-a)(1-a^{2})},
\nonumber\\
\langle\br^{4}\rangle_{r,a}^{\rm st}
&=\frac{24 v_0^{4}}{r^{4}(1-a)(1-a^{2})(1-a^{3})(1-a^{4})}.
\label{eq:r4_ballistic_partial}
\end{align}
With $\langle s\rangle_{r,a}^{\rm st}=v_0/[r(1-a)]$, Eq.~\eqref{eq:kurtosis} reduces to $\mu_4=3\langle s^{2}\rangle^{2}-2\langle s\rangle^{4}$, so that
\begin{equation}
\mathcal{K}^{\rm st}
=\frac{(1-a)^{2}(1+a)(7+4a+4a^{2}+a^{3})}{(1+a^{2})(1+a+a^{2})(5-2a-a^{2})}.
\label{eq:K_ballistic_partial}
\end{equation}
At $a=0$ this is $7/5$; it decreases monotonically and vanishes as $\tfrac{8}{3}(1-a)^{2}$ for $a\to1^{-}$.
The second moment in Eq.~\eqref{eq:r4_ballistic_partial} agrees with Eq.~\eqref{eq:MSD_partial_compact} in the same limit, and both closed forms agree with Langevin simulations [Fig.~\ref{fig:kurtosis_partial}(a)].

\rev{Both limits} tend to the Gaussian value $0$ as $a\to1^{-}$, and so does $\mathcal{K}^{\rm st}$ for any $v_0$ at fixed $D$, $D_r$, and $\omega$.
The steady-state position is a weighted sum of independent excursions, $\br=\sum_{n\ge0}a^{n}\bm{\Delta}_{n}$ (Sec.~\ref{sec:partial}). The effective number of contributing excursions $N_{\rm eff}=(\sum_n a^{2n})^{2}/\sum_n a^{4n}=(1+a^{2})/(1-a^{2})$ diverges as $a\to1^{-}$. Consequently, the distribution approaches a Gaussian, with its mean and variance given by Eq.~\eqref{eq:mean_partial} and Eq.~\eqref{eq:var_partial}.
For a passive particle the excess kurtosis of a single excursion is reduced by exactly this factor, which gives Eq.~\eqref{eq:K_passive_partial} and its decay as $1-a$.
For $v_0>0$, $\mu_4$ is dominated by $|\langle\br\rangle_{r,a}^{\rm st}|^{4}\propto(1-a)^{-4}$, and $\mathcal{K}^{\rm st}$ vanishes faster, as $(1-a)^{2}$, both in the ballistic limit and in the hierarchy.
\rev{This faster decay reflects the normalization by $\mu_4$ rather than a faster approach of the fluctuations to Gaussian statistics. By the cumulant scaling of Sec.~\ref{sec:partial}, the standardized fourth cumulants decay as $(1-a^{2})^{2}/(1-a^{4})\simeq(1-a)$, and the affine-invariant measure of Eq.~\eqref{eq:mardia} indeed vanishes as $1-a$ for $v_0>0$ in the hierarchy.}
Figure~\ref{fig:kurtosis_partial}(b) shows the excess kurtosis of the active particle at the parameters of Fig.~\ref{fig:partial}(a).
As in the ballistic limit, $\mathcal{K}^{\rm st}$ decreases monotonically to $0$ for all three alignments; it stays positive, so the distribution remains leptokurtic.
At large $D_r$ and fixed $a<1$, the propulsion again acts as white noise and $\mathcal{K}^{\rm st}$ approaches Eq.~\eqref{eq:K_passive_partial} [right-axis marks in Fig.~\ref{fig:kurtosis_partial}(c)].

Figure~\ref{fig:kurtosis_partial}(c) also shows that partial resetting reduces the maximum value of the excess kurtosis.
For $a>0$ the large-$D_r$ limit, Eq.~\eqref{eq:K_passive_partial}, can exceed the $D_r\to0$ value.
At weak noise, the heading retains its reset direction, and the mean displacement is amplified by  $1/(1-a)$. The squared mean grows  faster than the variance, and the displaced distribution approaches a Gaussian as in the ballistic limit, Eq.~\eqref{eq:K_ballistic_partial}. At strong noise the mean displacement vanishes, and only the slower passive approach to a Gaussian remains, Eq.~\eqref{eq:K_passive_partial}.
We therefore define $a^{\mathcal{K}}$ as the largest rescaling factor for which $\mathcal{K}^{\rm st}(D_r)$ attains a maximum at finite $D_r$ that exceeds both the limiting values, $D_r\to0$ and $D_r\to\infty$.
At $a=0$ the second condition follows from the first, because $\mathcal{K}^{\rm st}$ approaches the passive value $1$ from above [Fig.~\ref{fig:kurtosis_complete}(a)].
At $u_{0z}=0$ this gives $a^{\mathcal{K}}\approx0.54$, whereas the MSD maximum survives up to $a^{\star}\approx0.96$, Eq.~\eqref{eq:astar}.
Partial resetting makes the steady-state position a sum of many excursions.
This averages out the heterogeneity between short excursions that stay near the precession circle and long ones that escape it, and thereby suppresses the maximum of the excess kurtosis.
The MSD maximum arises because the rotational noise increases the axial weight. The squared-mean displacement masks this maximum only at much larger rescaling factors, $a>a^{\star}\approx0.96$, well above $a^{\mathcal{K}}\approx0.54$.
For $a>a^{\mathcal{K}}$, $\mathcal{K}^{\rm st}$ increases monotonically with $D_r$ towards Eq.~\eqref{eq:K_passive_partial}.
\rev{The threshold $a^{\mathcal{K}}$ is specific to $\mathcal{K}^{\rm st}$.
For the affine-invariant measure of Eq.~\eqref{eq:mardia} at $u_{0z}=0$, the maximum lies near $D_r\approx0.02$ and exceeds both limiting values for all $a$ we examined, up to $a=0.98$.
The loss of the maximum of $\mathcal{K}^{\rm st}$ under partial resetting therefore results from the growth of the mean displacement, which enters $\mu_4$, rather than from Gaussianization of the fluctuations about the mean.}

\begin{figure*}
\centering
\includegraphics[width=\textwidth]{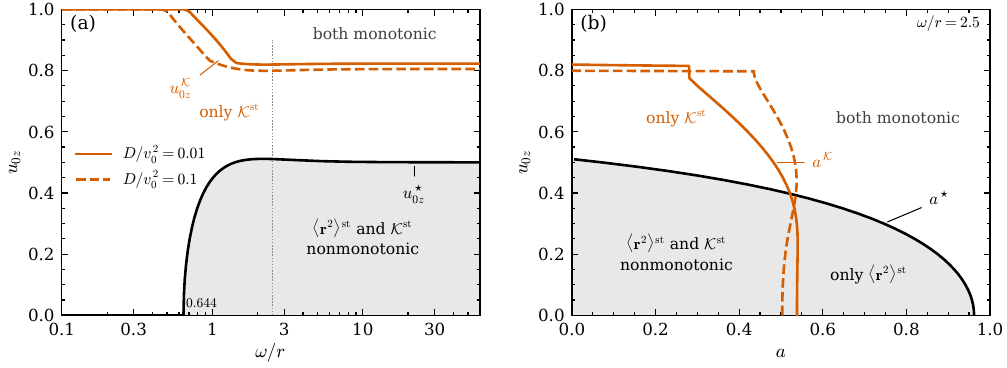}
\caption{Nonmonotonic regimes at $r=1$ and $v_0=10$.
(a) Complete resetting in the plane of torque and reset alignment.
Below the black curve, $u_{0z}^{\star}(\omega/r)$ of Eq.~\eqref{eq:ustar}, the steady-state MSD has a maximum as a function of $D_r$ (shaded).
Below the orange curves, $u_{0z}^{\mathcal{K}}(\omega/r)$ from the steady-state moment hierarchy, $\mathcal{K}^{\rm st}$ has an interior maximum in $D_r$ that exceeds its $D_r\to0$ value, for $D/v_0^{2}=0.01$ (solid) and $0.1$ (dashed).
The dotted line is $\omega/r=2.5$, the value used in Figs.~\ref{fig:msd} and \ref{fig:kurtosis_complete}.
(b) Partial resetting at $\omega/r=2.5$ in the plane of rescaling factor and reset alignment.
Left of the black curve, $a^{\star}(u_{0z})$ of Eq.~\eqref{eq:astar}, the steady-state MSD has a maximum in $D_r$ (shaded).
Left of the orange curves, $a^{\mathcal{K}}(u_{0z})$ from the steady-state moment hierarchy, $\mathcal{K}^{\rm st}$ has an interior maximum in $D_r$ that exceeds both its $D_r\to0$ and $D_r\to\infty$ values; line styles as in (a).}
\label{fig:phase}
\end{figure*}

\subsection{Nonmonotonic regimes}
\label{sec:nonmono}

The MSD and the excess kurtosis characterize distinct properties of the steady-state position distribution, and their nonmonotonicities have different physical significance.
A maximum of the steady-state MSD as a function of $D_r$ implies that rotational diffusion, which reduces the persistence length of a free swimmer, enlarges the spatial extent explored about the reset point; the dispersal is then maximal at an intermediate noise strength.
A maximum of $\mathcal{K}^{\rm st}$ as a function of $D_r$ identifies the noise strength at which the distribution is most leptokurtic, i.e., at which probability is most strongly shifted towards the reset point and the large excursions relative to a Gaussian.
In parameter regions where only one of the two quantities is nonmonotonic, rotational noise enhances either the spatial extent or the non-Gaussianity of the distribution, but not both \edit{(see Fig.~\ref{fig:posdist_regimes})}.
The thresholds $u_{0z}^{\star}$ and $u_{0z}^{\mathcal{K}}$, and their counterparts $a^{\star}$ and $a^{\mathcal{K}}$ under partial resetting, thus discriminate between noise-enhanced spreading and noise-enhanced non-Gaussianity, and both observables can be measured from the same single-particle trajectories.

Figure~\ref{fig:phase}(a) presents the thresholds for complete resetting in the $(\omega/r,u_{0z})$ plane.
The MSD has a maximum in $D_r$ for $u_{0z}<u_{0z}^{\star}$, a range that depends only on $\omega/r$, the mean precession angle between resets, and is independent of $D$ and $v_0$.
The threshold $u_{0z}^{\star}$ is nonzero only for $\omega/r>1/\sqrt{1+\sqrt{2}}\approx0.644$, so for weaker torque no alignment yields a maximum.
It reaches its largest value, $u_{0z}^{\star}=[(5-\sqrt{7})/9]^{1/2}\approx0.511$, at $\omega/r=(2+\sqrt{7})^{1/2}\approx2.16$, and tends to $0.5$ as $\omega/r\to\infty$, where only the axial term of Eq.~\eqref{eq:MSD_st} survives.
The excess kurtosis has a maximum in $D_r$ above its $D_r\to0$ value for $u_{0z}<u_{0z}^{\mathcal{K}}$, and this range has no onset torque.
For $\omega/r\lesssim0.68$ at $D/v_0^{2}=0.01$ and $\omega/r\lesssim0.49$ at $D/v_0^{2}=0.1$, the maximum exists for every alignment, including $\omega=0$, because excursions of short and long duration coexist without precession.
The torque raises this maximum, from $1.73$ at $\omega=0$ to $2.00$ at $\omega/r=2.5$ for $u_{0z}=0$, and for $\omega/r\gtrsim2$ restricts it to $u_{0z}<u_{0z}^{\mathcal{K}}\approx0.8$ at both values of $D/v_0^{2}$.
For all $\omega/r$, $u_{0z}^{\mathcal{K}}>u_{0z}^{\star}$, and for $\omega/r<0.644$ the excess kurtosis is nonmonotonic in $D_r$ while the MSD decreases monotonically for every alignment.

Figure~\ref{fig:phase}(b) compares the two thresholds under partial resetting at $\omega/r=2.5$, in the \rev{$(a,u_{0z})$} plane.
At $a=0$ the boundaries reduce to the complete-resetting values $u_{0z}^{\star}\approx0.51$ and $u_{0z}^{\mathcal{K}}\approx0.82$, where the dotted line $\omega/r=2.5$ in Fig.~\ref{fig:phase}(a) crosses the black and orange curves.
For transverse resets, $u_{0z}=0$, the maximum of the excess kurtosis disappears at a smaller rescaling factor $a$ than the MSD maximum, $a^{\mathcal{K}}\approx0.54$ compared with $a^{\star}\approx0.96$.
For $a^{\mathcal{K}}<a<a^{\star}$ only the MSD has a noise-induced maximum.
The two boundaries cross near $u_{0z}\approx0.4$.
For $0.4\lesssim u_{0z}<u_{0z}^{\mathcal{K}}$ the order is reversed, $a^{\mathcal{K}}>a^{\star}$, because $a^{\star}$ vanishes at $u_{0z}^{\star}\approx0.51$, whereas $a^{\mathcal{K}}$ remains nonzero up to $u_{0z}^{\mathcal{K}}\approx0.82$.
The two observables thus probe different features of the reset protocol: the MSD maximum persists up to $a^{\star}\approx0.96$ but requires $u_{0z}<u_{0z}^{\star}\approx0.51$, whereas the maximum of the excess kurtosis extends to $u_{0z}\approx0.82$ but requires $a\lesssim a^{\mathcal{K}}\approx0.54$.

\rev{These boundaries refer to $\mathcal{K}^{\rm st}$. For the affine-invariant measure of Eq.~\eqref{eq:mardia} at $\omega/r=2.5$, the maximum in $D_r$ exceeds the $D_r\to0$ value for every alignment we examined up to $u_{0z}=0.95$; for $u_{0z}\gtrsim0.6$ it lies near $D_r\approx0.8$. Under partial resetting it persists up to at least $a=0.98$ at $u_{0z}=0$. One conclusion is thus robust: for both measures the non-Gaussianity is nonmonotonic in $D_r$ over a wider range of reset alignments than the MSD. The ordering $a^{\mathcal{K}}<a^{\star}$, in contrast, is specific to $\mathcal{K}^{\rm st}$.}

The ratio $\omega/r$ is the mean precession angle between resets, so Fig.~\ref{fig:phase} identifies the reset protocols that produce each effect.

\edit{
The two maxima occur at different noise strengths because the two moments are dominated by excursions of different durations.
An excursion of duration $\rev{\tau}$ escapes the precession circle once $2D_r\rev{\tau}\gtrsim1$; the MSD is weighted by $\rev{\tau}^{2}re^{-r\rev{\tau}}$, which peaks at $\rev{\tau}\approx2/r$, whereas the fourth moment is weighted by $\rev{\tau}^{4}re^{-r\rev{\tau}}$, which peaks at $\rev{\tau}\approx4/r$.
Rotational noise therefore releases the long excursions that dominate $\langle\br^{4}\rangle_r^{\rm st}$ before the typical ones that dominate $\langle\br^{2}\rangle_r^{\rm st}$.
At weak noise only these long excursions escape, the contrast between the bounded core and the sparse tail is largest, and $\mathcal{K}^{\rm st}$ reaches its maximum, here at $D_r\approx0.09$ for $u_{0z}=0$.
At larger noise typical excursions escape as well, the distribution broadens as a whole and $\mathcal{K}^{\rm st}$ decreases, while the MSD continues to grow until the increase of the axial weight is balanced by the decrease of the persistence time $1/\lambda$, at $D_r\approx0.33$ [dashed and dotted lines in Fig.~\ref{fig:kurtosis_complete}(c)].
\rev{This argument is qualitative; the location of the MSD maximum is set by the balance between $S_{zz}$ and $1/\lambda$ derived in Sec.~\ref{sec:msd}.}
}

\section{Conclusions}
\label{sec:conclusions}
We have obtained exact steady-state moments for a torque-driven active Brownian particle in three dimensions whose position and heading are reset at random times.
The alignment $u_{0z}$ of the reset heading with the torque axis determines whether rotational noise enlarges or reduces the steady-state spread.
In the absence of noise, the swimmer follows a helical trajectory due to the torque. When the reset heading is perpendicular to the torque axis, this trajectory reduces to a circle of radius $v_0/\omega$, and the displacement between resets cannot exceed the circle's diameter.
For a transverse reset, weak rotational noise decreases the axial persistence time $1/\lambda$, but it also dephases the circular motion, which increases the transverse persistence time $\lambda/(\lambda^{2}+\omega^{2})$ when $\omega>\lambda$, and it raises the axial weight $S_{zz}$ toward its isotropic value $1/3$.
Since the axial component of the heading does not precess, this increase enlarges the displacement along the torque axis. Strong noise randomizes the heading on a timescale much shorter than the mean time $1/r$ between resets, and the active contribution to the spread vanishes as $D_r\to\infty$.
The spread thus peaks at an intermediate noise level provided the reset heading is sufficiently transverse, $u_{0z}<u_{0z}^{\star}(\omega/r)\le0.511$, which requires $\omega/r>0.644$ [Fig.~\ref{fig:phase}(a)].
This torque threshold lies below the two-dimensional condition $\omega>r$~\cite{Shee2026Steering}.

Partial resetting, which rescales the position by a factor $a$ so that the particle retains part of its previous displacement, leaves the orientational dynamics unchanged but lets displacements accumulate across resets. 
The MSD increases, but the added squared-mean contribution decreases monotonically with rotational noise, so the noise-induced maximum of the MSD disappears above a threshold rescaling factor $a^{\star}$.
The rescaling factor $a$ thus acts as a third control parameter, alongside the reset alignment $u_{0z}$ and the ratio $\omega/r$\rev{, although its effect is simple: the steady state is a geometric sum of independent complete-resetting excursions, so each cumulant of order $n$ is multiplied by $1/(1-a^{n})$, and $a^{\star}$ results from the competition between the variance and the squared mean}.
Without heading reset, the heading becomes uniformly distributed on the unit sphere, and the \edit{steady-state} MSD decreases monotonically with rotational noise for every $\omega$ and $a$.

The excess kurtosis, which quantifies the deviation of the position distribution from a Gaussian with the same mean and covariance, has a maximum at intermediate noise over a wider range of reset alignments than the MSD, $u_{0z}<u_{0z}^{\mathcal{K}}\approx\rev{0.82}$ compared with $u_{0z}<u_{0z}^{\star}\le0.511$\rev{, and with Mardia's affine-invariant kurtosis over an even wider range}.
For $\omega/r\lesssim0.68$ this maximum exists for every alignment, including the torque-free case. Under partial resetting the excess kurtosis vanishes as $a\to1$, and the distribution approaches a Gaussian.
For transverse resets its maximum disappears at $a^{\mathcal{K}}\approx0.54$, well below $a^{\star}\approx0.96$, so for $a^{\mathcal{K}}<a<a^{\star}$ the MSD retains its noise-induced maximum while the excess kurtosis has none [Fig.~\ref{fig:phase}(b)].
\rev{This threshold depends on the measure of non-Gaussianity: for Mardia's kurtosis the maximum persists as $a\to1$, so its loss for $\mathcal{K}^{\rm st}$ reflects the growing mean displacement.}

\paragraph*{Summary of exact results.}
The steady-state MSD is given in closed form by Eq.~\eqref{eq:MSD_st}, and the threshold alignment for its maximum by Eq.~\eqref{eq:ustar}.
Partial resetting amplifies the mean displacement by $1/(1-a)$ and the variance by $1/(1-a^{2})$ [Eqs.~\eqref{eq:mean_partial}--\eqref{eq:var_partial}], with the threshold rescaling factor given by Eq.~\eqref{eq:astar}; without heading reset the MSD is Eq.~\eqref{eq:MSD_noorient}.
The excess kurtosis has closed forms in the passive, ballistic, and axial-reset limits [Eqs.~\eqref{eq:r4_passive}--\eqref{eq:K_straight_Dr}] and, under partial resetting, approaches the Gaussian value as $1-a$ for a passive particle and as $(1-a)^{2}$ for $v_0>0$ \rev{(for the affine-invariant measure, as $1-a$ in both cases)} [Eqs.~\eqref{eq:K_passive_partial} and \eqref{eq:K_ballistic_partial}].

\paragraph*{Limitations.}
Here the torque axis is fixed, whereas in bottom-heavy or magnetotactic swimmers it is only partially aligned by gravity or a field and fluctuates thermally.
These fluctuations, which add orientational noise, could be included by extending the moment hierarchy to the axis orientation.
A spread in the reset position, centered on the origin and independent of the dynamics, adds its variance to the MSD without changing its dependence on $D_r$\rev{, and a spread in the reset heading enters the MSD only through $\overline{u_{0z}^{2}}$ (Sec.~\ref{sec:msd})}.
\rev{In gravitactic and magnetotactic swimmers the field also exerts an aligning torque, $\propto\bu\times(\hat{\mathbf{z}}\times\bu)$, which drives the heading toward the field and competes with the noise-induced increase of $S_{zz}$. This term couples moments of degree $n$ to those of degree $n+1$, so the hierarchy no longer closes; the present results apply when the alignment time is long compared with $1/r$.}
A finite return time~\cite{Besga2020,Faisant2021} or an incomplete reset of the heading, by contrast, changes the renewal structure and is left for future work.
Hydrodynamic and wall interactions~\cite{Lauga2006,Elgeti2010} are neglected, and the swimming speed is constant; speed fluctuations could be included in the moment hierarchy as in Ref.~\cite{SheeChaudhuri2022}.

\paragraph*{Experimental implications.}
Three-dimensional tracking~\cite{Su2012,Jikeli2015} would allow these predictions to be tested.
For bottom-heavy Janus colloids, which rotate at up to about $2~{\rm rad\,s^{-1}}$~\cite{Campbell2017}, optical-trap resetting about once per second~\cite{Tal-Friedman2020,Besga2020,Faisant2021,Goerlich2025} gives $\omega/r\approx2$, and the MSD maximum for $u_{0z}=0$, at $D_r\approx0.28\,r$, corresponds to particles about $1.7~\mu$m in diameter in water at room temperature\rev{, provided gravitational alignment of the heading is slow compared with resetting}.
Optical resetting spans rates from a few per minute~\cite{Tal-Friedman2020} to hundreds per second~\cite{Besga2020}, and the rotation of magnetically driven particles follows the applied field~\cite{Baraban2012,Tierno2008,Ghosh2009,Zhang2009,Erglis2007}, so $\omega/r$ can be swept across $0.644$; reorienting the field at each reset then sets the reset heading~\cite{Esquivel1986,Baraban2012,Lozano2016}.
In sea-urchin sperm, which swim on helices~\cite{Jikeli2015}, the sharp turn after the loss of a chemoattractant gradient~\cite{Jikeli2015,Alvarez2014} acts as an orientational reset without positional reset~\edit{\cite{Kundu2026}}, so only the orientational predictions apply.

\paragraph*{Potential applications.}
These results give design criteria for protocols that repeatedly return a chiral swimmer to a release point with a chosen heading.
For microrobots in targeted delivery or local sampling~\cite{Nelson2010,Ghosh2009,Zhang2009,Klumpp2019}, the explored region is set by $\omega/r$, $u_{0z}$, $D_r$, and $a$. 
In search with resetting~\cite{Evans2011,Evans2020,Benichou2011,Volpe2017,OlsenLowenCaprini2026,Sar2023}, the maximum of the excess kurtosis marks the noise level at which the position distribution combines the sharpest central peak with the heaviest tail relative to a Gaussian, which may favor the detection of distant targets.
Programmable robots reproduce active Brownian motion~\cite{Paramanick2024robot} and reorient toward a target when homing, much like an orientational reset~\cite{Pramanick2024}; in them, $\omega$, $D_r$, $r$, and $\bu_0$ can all be set in software.

\begin{acknowledgments}
P.S.P.\ acknowledges research support from the Korea Institute for
Advanced Study through individual KIAS Grant No.~CG085601.
A.P.\ acknowledges financial support from the Department of Atomic Energy, Government of India, under Project Identification Number RTI-4012. A.P. also acknowledges the computational facilities provided by the Department of Theoretical Physics, TIFR, Mumbai, and thanks Ajay Salve and Kapil Ghadiali for computational support.

\end{acknowledgments}

\paragraph{Author contributions}
A.S. and A.P. contributed equally to this work. A.S. and P.S.P. are the corresponding authors.

\paragraph{Data availability}
\edit{The analytic results are given in closed form in the main text and appendices.
The code for the numerical moment hierarchy, the Langevin simulations and the figures is available at \url{https://github.com/amirshee93/active-chiral-3d-resetting} and archived on Zenodo at \url{https://doi.org/10.5281/zenodo.25281170}.}

\appendix
\numberwithin{equation}{section}

\section{Angular Langevin equations}
\label{app:angles}

The Cartesian It\^{o} equation on the unit sphere is Eq.~\eqref{eq:du}~\cite{Ito1975,VandenBerg1985,Mijatovic2020}.
It preserves $|\bu|=1$: with \rev{$du_i\,du_j=2D_r(\delta_{ij}-u_iu_j)\,dt$}, It\^{o}'s lemma gives
\begin{equation*}d|\bu|^{2}=2\bu\cdot d\bu+2D_r\,{\rm tr}(\mathbb{I}-\bu\bu)\,dt=-4D_r\,dt+4D_r\,dt=0,\end{equation*}
because $\bu\cdot(\bm{\omega}\times\bu)=0$ and $\bu\cdot(\mathbb{I}-\bu\bu)=0$.
Let $\theta=\arccos u_z$ and $\phi=\arctan(u_y/u_x)$.
Since $(\bm{\omega}\times\bu)_z=0$, the drift of $u_z$ is $-2D_ru_z$, and \rev{$(du_z)^{2}=2D_r\sin^{2}\theta\,dt$}.
With $\theta'(u_z)=-1/\sin\theta$ and $\theta''(u_z)=-\cos\theta/\sin^{3}\theta$, It\^{o}'s lemma gives
\begin{align}
d\theta&=\theta'\,du_z+\tfrac12\theta''\,\rev{(du_z)^{2}}\nonumber\\
&=\Big(\frac{2D_r\cos\theta}{\sin\theta}-\frac{D_r\cos\theta}{\sin\theta}\Big)dt+\sqrt{2D_r}\,dW_\theta ,
\end{align}
where $dW_\theta=\hat{\mathbf{e}}_\theta\cdot d\bm{W}$ is a unit Wiener increment because $\hat{\mathbf{e}}_\theta\cdot(\mathbb{I}-\bu\bu)\cdot\hat{\mathbf{e}}_\theta=1$.
This is Eq.~\eqref{eq:theta}.
For $\phi$, $\partial_{u_x}\phi=-u_y/\sin^{2}\theta$ and $\partial_{u_y}\phi=u_x/\sin^{2}\theta$.
The drift $-2D_r\bu$ is radial in the $(u_x,u_y)$ plane and does not change $\phi$, the torque contributes $\omega$, and the It\^{o} correction $D_r\sum_{ij}(\delta_{ij}-u_iu_j)\partial_i\partial_j\phi$ vanishes because $\phi$ is harmonic in the plane and homogeneous of degree zero.
The noise $\hat{\mathbf{e}}_\phi\cdot d\bm{W}/\sin\theta$ gives Eq.~\eqref{eq:phi}.
The backward generator of Eqs.~\eqref{eq:theta} and \eqref{eq:phi}, $D_r[\partial_\theta^{2}+\cot\theta\,\partial_\theta+\sin^{-2}\theta\,\partial_\phi^{2}]+\omega\partial_\phi=D_r\bR^{2}+\omega\bR_z$, is the adjoint of the orientational part of Eq.~\eqref{eq:fpe}.

\section{Orientation moments}
\label{app:corr}

For $\psi=u_{\beta}$, $\bR^{2}\psi=-2\psi$ and $\bR_z u_x=-u_y$, $\bR_z u_y=u_x$, $\bR_z u_z=0$.
Equation~\eqref{eq:moment} therefore reads
\begin{align}
(s+2D_r)\langle u_x\rangle_s+\omega\langle u_y\rangle_s&=u_{0x},
\\
(s+2D_r)\langle u_y\rangle_s-\omega\langle u_x\rangle_s&=u_{0y},
\\
(s+2D_r)\langle u_z\rangle_s&=u_{0z}.
\end{align}
Inversion yields
\begin{align}
\langle u_x(t)\rangle&=e^{-2D_r t}\big[u_{0x}\cos(\omega t)-u_{0y}\sin(\omega t)\big],
\\
\langle u_y(t)\rangle&=e^{-2D_r t}\big[u_{0y}\cos(\omega t)+u_{0x}\sin(\omega t)\big],
\\
\langle u_z(t)\rangle&=u_{0z}\,e^{-2D_r t}.
\end{align}
Contracting with $\bu_0$ gives Eq.~\eqref{eq:C_free}.
The resetting formula~\eqref{eq:Cor_reset_full} follows by direct integration of Eq.~\eqref{eq:renewal}, and the steady-state value~\eqref{eq:Cor_reset_ss} follows from Eq.~\eqref{eq:fvt}, i.e., by multiplying the Laplace transform of $C(t)$ by $r$ and setting $s=r$.
The second moment along the torque axis, $S_{zz}=\langle u_z^{2}\rangle_r^{\rm st}$ of Eq.~\eqref{eq:MSD_st}, decouples,
\begin{equation}
\langle u_z^{2}\rangle_r^{\rm st}=\frac{2D_r+r u_{0z}^{2}}{r+6D_r},
\label{eq:Szz}
\end{equation}
because $\bR^{2}(u_z^{2})=-6u_z^{2}+2$ and $\bR_z u_z^{2}=0$.
More generally, for a homogeneous polynomial $f_n(\bu)$ of degree $n$ restricted to the unit sphere,
\begin{align}
\bR^{2}f_n&=\big[\nabla_{\bu}^{2}f_n-n(n+1)f_n\big]_{|\bu|=1},\nonumber\\
\bR_z f&=u_x\partial_{u_y}f-u_y\partial_{u_x}f,
\label{eq:LB_poly}
\end{align}
which follows from $\nabla^{2}=\partial_\rho^{2}+2\rho^{-1}\partial_\rho+\rho^{-2}\bR^{2}$ in spherical coordinates.
Hence $\bR^{2}u_\alpha=-2u_\alpha$ and $\bR^{2}(u_\alpha u_\beta)=2\delta_{\alpha\beta}-6u_\alpha u_\beta$.
With $S_{\alpha\beta}=\langle u_\alpha u_\beta\rangle_r^{\rm st}$ and $\mu=r+6D_r$, the steady-state balance $0=\langle\mathcal{L}\psi\rangle-r\langle\psi\rangle+r\psi(\bu_0)$ gives Eq.~\eqref{eq:Szz} and
\begin{align}
\mu S_{xz}+\omega S_{yz}&=r u_{0x}u_{0z},\nonumber\\
\mu S_{yz}-\omega S_{xz}&=r u_{0y}u_{0z},\nonumber\\
\mu (S_{xx}-S_{yy})+4\omega S_{xy}&=r(u_{0x}^{2}-u_{0y}^{2}),\nonumber\\
\mu S_{xy}-\omega (S_{xx}-S_{yy})&=r u_{0x}u_{0y},
\label{eq:Sab}
\end{align}
with $S_{xx}+S_{yy}=1-S_{zz}$.
Only $S_{zz}$ enters $\langle\br\cdot\bu\rangle$ (Appendix~\ref{app:msd}); the components~\eqref{eq:Sab} enter the anisotropic second moments $\langle r_ir_j\rangle$ needed for $\mu_4$.

\begin{figure*}
\centering
\includegraphics[width=\textwidth]{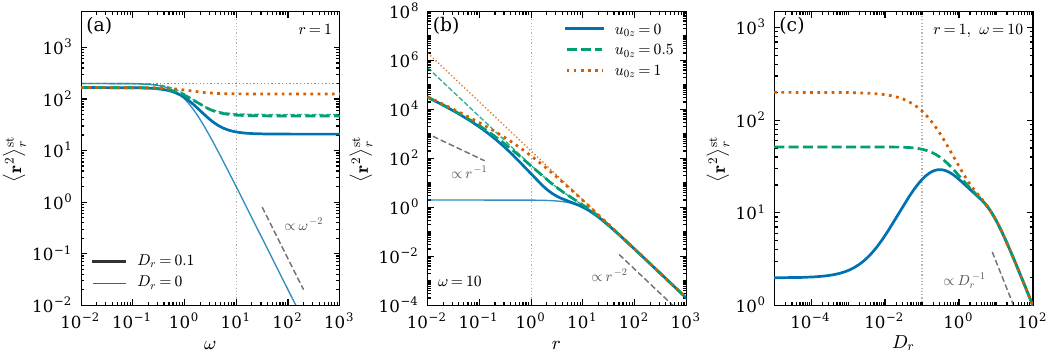}
\caption{Analytic steady-state MSD at $D=0$ and $v_0=10$ along three cuts through $(r,\omega,D_r)=(1,10,0.1)$ (dotted vertical lines).
Solid, dashed, and dotted curves are $u_{0z}=0$, $0.5$, and $1$.
In (a) and (b), thick curves are Eq.~\eqref{eq:MSD_st} at $D_r=0.1$ and thin curves are its deterministic limit $D_r=0$, Eq.~\eqref{eq:msd_det}.
Gray dashed segments indicate power laws.
(a) Versus $\omega$ at $r=1$.
At $D_r=0$ the large-$\omega$ decay is $\omega^{-2}$ for $u_{0z}=0$, and the $u_{0z}=1$ curve is flat, $2v_0^{2}/r^{2}$; at $D_r=0.1$ every alignment saturates at Eq.~\eqref{eq:msd_fastw}.
(b) Versus $r$ at $\omega=10$.
At large $r$ every curve decays as $2v_0^{2}/r^{2}$.
As $r\to0$ the $D_r=0.1$ curves merge into the $u_{0z}$-independent $1/r$ growth of Eq.~\eqref{eq:msd_weakr}, whereas at $D_r=0$ they grow as $2v_0^{2}u_{0z}^{2}/r^{2}$ for $u_{0z}>0$ and saturate at $2v_0^{2}/\omega^{2}$ for $u_{0z}=0$.
(c) Versus $D_r$ at $r=1$ and $\omega=10$.
As $D_r\to0$ the curves tend to the $D_r=0$ values of (a) and (b) at $(r,\omega)=(1,10)$; at large $D_r$ they decay as $v_0^{2}/(rD_r)$.
\edit{At $\omega/r=10$, Eq.~\eqref{eq:ustar} gives $u_{0z}^{\star}\approx0.501$, so both $u_{0z}=0$ and $u_{0z}=0.5$ have a maximum; for $u_{0z}=0.5$ it exceeds the $D_r\to0$ value by only $3\times10^{-5}$ and is not visible on this scale.}}
\label{fig:msd_appendix}
\end{figure*}

\section{Mean-squared displacement}
\label{app:msd}

In the complete-resetting steady state the moment equation is the free generator balanced by $-r\langle\psi\rangle+r\psi(\mathbf{0},\bu_0)$.
For $\psi=r_{\alpha}u_{\beta}$ one has $\bu\cdot\nabla\psi=u_\alpha u_\beta$, $\nabla^{2}\psi=0$, $\bR^{2}\psi=-2\psi$, and $\bR_z\psi=r_\alpha(\hat{\mathbf{z}}\times\bu)_\beta$, while a reset sends $\psi\to0$.
With $M_{\alpha\beta}=\langle r_\alpha u_\beta\rangle_r^{\rm st}$ and $\lambda=r+2D_r$,
\begin{align}
\lambda M_{\alpha x}+\omega M_{\alpha y}&=v_0S_{\alpha x},\nonumber\\
\lambda M_{\alpha y}-\omega M_{\alpha x}&=v_0S_{\alpha y},\nonumber\\
\lambda M_{\alpha z}&=v_0S_{\alpha z}.
\label{eq:Mab}
\end{align}
For each $\alpha$ the first two equations form a $2\times2$ system with determinant $\lambda^{2}+\omega^{2}$, so
\begin{align}
M_{\alpha x}&=v_0\frac{\lambda S_{\alpha x}-\omega S_{\alpha y}}{\lambda^{2}+\omega^{2}},\quad
M_{\alpha z}=\frac{v_0S_{\alpha z}}{\lambda},\nonumber\\
M_{\alpha y}&=v_0\frac{\lambda S_{\alpha y}+\omega S_{\alpha x}}{\lambda^{2}+\omega^{2}}.
\end{align}
In the trace $M_{xx}+M_{yy}+M_{zz}$ the $\omega$ terms cancel because $S_{xy}=S_{yx}$, and with $S_{xx}+S_{yy}=1-S_{zz}$ the contraction is
\begin{equation}
\langle\br\cdot\bu\rangle_r^{\rm st}
=v_0\left[
\frac{S_{zz}}{\lambda}
+\frac{\lambda(1-S_{zz})}{\lambda^{2}+\omega^{2}}
\right],
\label{eq:ru}
\end{equation}
with $S_{zz}$ from Eq.~\eqref{eq:Szz}.
For $\psi=\br^{2}$ one has $\bu\cdot\nabla\psi=2\br\cdot\bu$ and $\nabla^{2}\psi=6$, so
\begin{equation}
\langle\br^{2}\rangle_r^{\rm st}
=\frac{6D+2v_0\langle\br\cdot\bu\rangle_r^{\rm st}}{r}.
\label{eq:msd_from_ru}
\end{equation}
Since $\lambda(1-S_{zz})+(\lambda^{2}+\omega^{2})S_{zz}/\lambda=\lambda+\omega^{2}S_{zz}/\lambda$,
\begin{equation*}
\frac{2v_0}{r}\langle\br\cdot\bu\rangle_r^{\rm st}=\frac{2v_0^{2}}{r(\lambda^{2}+\omega^{2})}\Big[\lambda+\frac{\omega^{2}S_{zz}}{\lambda}\Big],
\end{equation*}
which with Eq.~\eqref{eq:Szz} is the active part of Eq.~\eqref{eq:MSD_st}.

Further limits of Eq.~\eqref{eq:MSD_st} isolate the roles of $r$ and $D_r$.
For $r\gg D_r,\omega$,
\begin{equation}
\langle\br^{2}\rangle_r^{\rm st}
=\frac{6D}{r}+\frac{2v_0^{2}}{r^{2}}+O(r^{-3}),
\label{eq:msd_fastr}
\end{equation}
and for $D_r\gg r,\omega$ the active term crosses over to $v_0^{2}/(rD_r)$.
As $r\to0$ the steady state ceases to exist, and $\langle\br^{2}\rangle_r^{\rm st}$ diverges as $1/r$ with a coefficient independent of $u_{0z}$, because the free particle loses the memory of $\bu_0$ on the time $1/(2D_r)$, much shorter than the mean time $1/r$ between resets:
\begin{equation}
\lim_{r\to 0} r\,\langle\br^{2}\rangle_r^{\rm st}
=6D+\frac{2v_0^{2}\big(12D_r^{2}+\omega^{2}\big)}{6D_r\big(\omega^{2}+4D_r^{2}\big)}.
\label{eq:msd_weakr}
\end{equation}
In the deterministic limit $D=D_r=0$,
\begin{equation}
\langle\br^{2}\rangle_r^{\rm st}
=\frac{2v_0^{2}\big(r^{2}+\omega^{2}u_{0z}^{2}\big)}{r^{2}\big(r^{2}+\omega^{2}\big)}.
\label{eq:msd_det}
\end{equation}
For $\omega\ll r$ this is $2v_0^{2}/r^{2}$ for every alignment, since a reset terminates a straight run of mean duration $1/r$.
For $\omega\gg r$ at fixed $u_{0z}>0$ it tends to $2v_0^{2}u_{0z}^{2}/r^{2}$, the contribution of the axial velocity component; at $u_{0z}=0$ it equals $2v_0^{2}/(r^{2}+\omega^{2})$ exactly and decays as $\omega^{-2}$.
Equation~\eqref{eq:msd_det} also follows by averaging the squared displacement $|\br(\rev{\tau})|^{2}$ along a noiseless helix over the age density $re^{-r\rev{\tau}}$, which independently checks the dependence on $\omega$ and $u_{0z}$ at $D_r=0$.
Figure~\ref{fig:msd_appendix} compares Eq.~\eqref{eq:MSD_st} at $D=0$ with this deterministic limit along cuts in $\omega$, $r$, and $D_r$.

The threshold~\eqref{eq:ustar} is the zero of the linear coefficient in $D_r$ of Eq.~\eqref{eq:MSD_st} at $D=0$.
With $x=D_r/r$ and $\alpha=\omega/r$, Eq.~\eqref{eq:MSD_st} at $D=0$ is $(2v_0^{2}/r^{2})F(x;\alpha,u_{0z})$ with $F$ of Sec.~\ref{sec:partial}, and
\begin{equation}
\partial_xF\big|_{x=0}=\frac{2\big[\alpha^{4}(1-4u_{0z}^{2})+2\alpha^{2}(1-3u_{0z}^{2})-1\big]}{(1+\alpha^{2})^{2}},
\end{equation}
which is positive if and only if $u_{0z}^{2}<(\alpha^{4}+2\alpha^{2}-1)/(4\alpha^{4}+6\alpha^{2})$, Eq.~\eqref{eq:ustar}.
The numerator is positive only for $\alpha^{2}>\sqrt2-1$, that is, $r^{2}<\omega^{2}(1+\sqrt{2})$.
Setting $du_{0z}^{\star2}/d(\alpha^{2})=0$ gives $\alpha^{4}-4\alpha^{2}-3=0$, so the window is widest at $\alpha^{2}=2+\sqrt7$, where $u_{0z}^{\star2}=(5-\sqrt7)/9$; as $\alpha\to\infty$, $u_{0z}^{\star}\to1/2$.

The limits $\omega\to0$, $\omega\to\infty$, and $r\to0$ were checked against series expansions of Eq.~\eqref{eq:MSD_st}.

\section{Partial-resetting hierarchy}
\label{app:partial}

With the rule~\eqref{eq:partial}, the probability density obeys
\begin{equation}
\begin{split}
\partial_t P={}&D\nabla^{2}P+D_r\bR^{2}P-v_0\bu\cdot\nabla P-\bm{\omega}\cdot\bR P-rP
\\&+\frac{r}{a^{3}}\,\delta(\bu-\bu_0)\int d\bu'\,P(\br/a,\bu',t),
\end{split}
\end{equation}
where the first four terms are those of Eq.~\eqref{eq:fpe}, $-rP$ is the loss at a reset, and the last term is the gain: a particle at $\br/a$ is moved to $\br$ with heading $\bu_0$, and $a^{-3}$ is the Jacobian of $\br\to a\br$ in three dimensions.
Multiplying by an observable $\psi(\br,\bu)$, integrating by parts in the first four terms, and substituting $\br=a\mathbf{s}$ in the gain term, so that $d^{3}\br=a^{3}d^{3}\mathbf{s}$ cancels $a^{-3}$, gives the steady-state balance
\begin{equation}
0=\langle\mathcal{L}\psi\rangle_{r,a}^{\rm st}-r\langle\psi(\br,\bu)\rangle_{r,a}^{\rm st}+r\langle\psi(a\br,\bu_0)\rangle_{r,a}^{\rm st},
\label{eq:balance_partial}
\end{equation}
with $\mathcal{L}=v_0\bu\cdot\nabla+D\nabla^{2}+D_r\bR^{2}+\omega\bR_z$ the generator of Eq.~\eqref{eq:moment}, the adjoint of the operator in Eq.~\eqref{eq:fpe}.
For observables that depend only on $\bu$, $\psi(a\br,\bu_0)=\psi(\bu_0)$ does not depend on $a$, so Eq.~\eqref{eq:balance_partial} is the complete-resetting balance and all orientation moments, in particular Eq.~\eqref{eq:Szz}, are unchanged.

For $\psi=r_{\alpha}$, $\mathcal{L}r_\alpha=v_0u_\alpha$ and $\psi(a\br,\bu_0)=a\,r_\alpha$, so Eq.~\eqref{eq:balance_partial} gives $0=v_0\langle u_\alpha\rangle_r^{\rm st}-r(1-a)\langle r_\alpha\rangle_{r,a}^{\rm st}$, that is,
\begin{equation}
\langle r_{\alpha}\rangle_{r,a}^{\rm st}
=\frac{v_0\langle u_{\alpha}\rangle_r^{\rm st}}{r(1-a)},
\end{equation}
which is Eq.~\eqref{eq:mean_partial}, since $\langle u_\alpha\rangle_r^{\rm st}$ is independent of $a$.
For $\psi=r_{\alpha}u_{\beta}$ one has $\bu\cdot\nabla\psi=u_\alpha u_\beta$, $\nabla^{2}\psi=0$, $\bR^{2}\psi=-2\psi$, and $\bR_z\psi=r_\alpha(\hat{\mathbf{z}}\times\bu)_\beta$, as before Eq.~\eqref{eq:Mab}, while now $\psi(a\br,\bu_0)=a\,r_\alpha u_{0\beta}$ instead of $0$.
The balance is therefore Eq.~\eqref{eq:Mab} with the additional source $a r\,m_\alpha u_{0\beta}$ on the right-hand side, where $m_\alpha=\langle r_\alpha\rangle_{r,a}^{\rm st}$.

Because Eq.~\eqref{eq:Mab} is linear, $\langle r_\alpha u_\beta\rangle_{r,a}^{\rm st}$ is the complete-resetting solution $M_{\alpha\beta}$ plus the response to the new source.
For $\psi=u_\beta$ the balance gives $\lambda\langle u_x\rangle_r^{\rm st}+\omega\langle u_y\rangle_r^{\rm st}=ru_{0x}$, $\lambda\langle u_y\rangle_r^{\rm st}-\omega\langle u_x\rangle_r^{\rm st}=ru_{0y}$, and $\lambda\langle u_z\rangle_r^{\rm st}=ru_{0z}$ (Appendix~\ref{app:corr}), which has the same left-hand side as Eq.~\eqref{eq:Mab} at fixed $\alpha$.
The new source $a\,m_\alpha\,(ru_{0\beta})$ therefore produces the response $a\,m_\alpha\langle u_\beta\rangle_r^{\rm st}$, and
\begin{equation}
\langle r_\alpha u_\beta\rangle_{r,a}^{\rm st}=M_{\alpha\beta}+a\,m_\alpha\langle u_\beta\rangle_r^{\rm st}.
\end{equation}
With $\bm{m}=v_0\langle\bu\rangle_r^{\rm st}/[r(1-a)]$, $\langle u_z\rangle_r^{\rm st}=ru_{0z}/\lambda$, and $\langle u_x+iu_y\rangle_r^{\rm st}=r(u_{0x}+iu_{0y})/(\lambda-i\omega)$, the added term in the trace is, with $k=a/(1-a)$,
\begin{equation}
a\,\bm{m}\cdot\langle\bu\rangle_r^{\rm st}
=\frac{a\,v_0}{r(1-a)}\,\big|\langle\bu\rangle_r^{\rm st}\big|^{2}
=k\,r\,v_0\Big[\frac{u_{0z}^{2}}{\lambda^{2}}+\frac{1-u_{0z}^{2}}{\lambda^{2}+\omega^{2}}\Big],
\end{equation}
and adding the complete-resetting trace of Appendix~\ref{app:msd} gives
\begin{align}
\langle\br\cdot\bu\rangle_{r,a}^{\rm st}
&=v_0\Biggl[
\frac{\lambda S_{zz}+k r u_{0z}^{2}}{\lambda^{2}}
\\&\qquad+\frac{\lambda(1-S_{zz})+k r(1-u_{0z}^{2})}{\lambda^{2}+\omega^{2}}
\Biggr],
\label{eq:ru_partial}
\end{align}
where the terms without $k$ are $\langle\br\cdot\bu\rangle_{r,0}^{\rm st}$ of Appendix~\ref{app:msd}, and the terms with $k$ are $a\,\bm{m}\cdot\langle\bu\rangle_r^{\rm st}=r(1-a)\,|\bm{m}|^{2}a/v_0$.
For $\psi=\br^{2}$, $\mathcal{L}\psi=6D+2v_0\,\br\cdot\bu$ and $\psi(a\br,\bu_0)=a^{2}\br^{2}$, so Eq.~\eqref{eq:balance_partial} gives
\begin{equation}
\langle\br^{2}\rangle_{r,a}^{\rm st}
=\frac{6D+2v_0\langle\br\cdot\bu\rangle_{r,a}^{\rm st}}{r(1-a^{2})}.
\label{eq:msd_partial_ru}
\end{equation}
Inserting Eq.~\eqref{eq:ru_partial} and using $\langle\br^{2}\rangle_{r,0}^{\rm st}=[6D+2v_0\langle\br\cdot\bu\rangle_{r,0}^{\rm st}]/r$ gives
\begin{equation}
\langle\br^{2}\rangle_{r,a}^{\rm st}
=\frac{\langle\br^{2}\rangle_{r,0}^{\rm st}}{1-a^{2}}+\frac{2a(1-a)}{1-a^{2}}\,|\bm{m}|^{2},
\end{equation}
which is Eq.~\eqref{eq:MSD_partial_compact} because $2a(1-a)/(1-a^{2})=2a/(1+a)$.
Subtracting $|\bm{m}|^{2}$ and using $|\bm{m}|^{2}=\big|\langle\br\rangle_{r,0}^{\rm st}\big|^{2}/(1-a)^{2}$ from Eq.~\eqref{eq:mean_partial} gives $\sigma_{r,a}^{2}=\big[\langle\br^{2}\rangle_{r,0}^{\rm st}-\big|\langle\br\rangle_{r,0}^{\rm st}\big|^{2}\big]/(1-a^{2})$, which is Eq.~\eqref{eq:var_partial}.
Setting $a=0$ returns Eq.~\eqref{eq:MSD_st}.

For $\psi=\br^{4}$ one has $\bu\cdot\nabla\psi=4\br^{2}(\br\cdot\bu)$ and $\nabla^{2}\psi=20\br^{2}$, while $\bR^{2}\psi=\bR_z\psi=0$.
A reset replaces $\psi$ by $a^{4}\psi$, so
\begin{equation}
r(1-a^{4})\langle\br^{4}\rangle_{r,a}^{\rm st}
=4v_0\langle\br^{2}(\br\cdot\bu)\rangle_{r,a}^{\rm st}
+20D\langle\br^{2}\rangle_{r,a}^{\rm st},
\end{equation}
which is Eq.~\eqref{eq:r4_partial}.
At $v_0=0$ and at $D=D_r=\omega=0$ this relation closes as described in Sec.~\ref{sec:kurtosis}, because in the first case the $v_0$ term is absent, so that $\langle\br^{4}\rangle_{r,a}^{\rm st}=20D\langle\br^{2}\rangle_{r,a}^{\rm st}/[r(1-a^{4})]$ with $\langle\br^{2}\rangle_{r,a}^{\rm st}=6D/[r(1-a^{2})]$, and in the second the heading stays $\bu_0$, so that $\br=s\,\bu_0$ with $s=\br\cdot\bu_0$, $\br^{4}=s^{4}$, and the chain $\langle s^{n}\rangle_{r,a}^{\rm st}=n v_0\langle s^{n-1}\rangle_{r,a}^{\rm st}/[r(1-a^{n})]$ follows from $\mathcal{L}s^{n}=nv_0s^{n-1}$ and the reset $s^{n}\to a^{n}s^{n}$; together with the first and second moments, this gives Eqs.~\eqref{eq:K_passive_partial} and \eqref{eq:K_ballistic_partial}, which return Eqs.~\eqref{eq:r4_passive} and \eqref{eq:r4_ballistic} at $a=0$.

For general parameters the fourth moment requires
$\langle\br^{2}(\br\cdot\bu)\rangle_{r,a}^{\rm st}$.
We take as unknowns the steady-state averages of the monomials
$x^{i}y^{j}z^{p}u_x^{l}u_y^{m}u_z^{n}$ with $i+j+p+l+m+n\le4$,
using $u_x^{2}=1-u_y^{2}-u_z^{2}$ to keep $l\in\{0,1\}$.
This set is closed: $v_0\bu\cdot\nabla$ trades one power of $\br$ for one of $\bu$,
$D\nabla^{2}$ removes two powers of $\br$, $D_r\bR^{2}$ does not raise the degree,
and $\omega\bR_z$ and the reset term $a^{i+j+p}u_{0x}^{l}u_{0y}^{m}u_{0z}^{n}$ preserve it.
For a monomial $\psi=x^{i}y^{j}z^{p}u_x^{l}u_y^{m}u_z^{n}$ with $q=l+m+n$, Eq.~\eqref{eq:LB_poly} gives the generator explicitly,
\begin{align}
\frac{\mathcal{L}\psi}{\psi}={}&v_0\Big(\frac{i\,u_x}{x}+\frac{j\,u_y}{y}+\frac{p\,u_z}{z}\Big)\nonumber\\
&+D\Big[\frac{i(i-1)}{x^{2}}+\frac{j(j-1)}{y^{2}}+\frac{p(p-1)}{z^{2}}\Big]\nonumber\\
&+D_r\Big[\frac{l(l-1)}{u_x^{2}}+\frac{m(m-1)}{u_y^{2}}\nonumber\\
&\qquad+\frac{n(n-1)}{u_z^{2}}-q(q+1)\Big]\nonumber\\
&+\omega\Big(\frac{m\,u_x}{u_y}-\frac{l\,u_y}{u_x}\Big),
\end{align}
where every term of $\mathcal{L}\psi$ is again a polynomial.
The steady-state balance for each monomial with $i+j+p+q\ge1$ is
\begin{equation}
\langle\mathcal{L}\psi\rangle_{r,a}^{\rm st}-r\langle\psi\rangle_{r,a}^{\rm st}+r\,a^{i+j+p}u_{0x}^{l}u_{0y}^{m}u_{0z}^{n}\langle x^{i}y^{j}z^{p}\rangle_{r,a}^{\rm st}=0,
\end{equation}
with $\langle1\rangle=1$; the reset term follows from $\psi(a\br,\bu_0)=a^{i+j+p}x^{i}y^{j}z^{p}\,u_{0x}^{l}u_{0y}^{m}u_{0z}^{n}$.
For $l=1$ the $v_0$ term ($i\,u_x/x$) and the $\omega$ term ($m\,u_x/u_y$) produce $u_x^{2}$, which is reduced with $u_x^{2}=1-u_y^{2}-u_z^{2}$; keeping instead all $209$ nonconstant monomials of degree at most four without this reduction gives identical moments.
The system is block lower triangular in the positional degree $i+j+p$; with the reduction it has $181$ unknowns and is solved numerically at each parameter point.
Its first and second moments reproduce Eqs.~\eqref{eq:mean_partial} and \eqref{eq:MSD_partial_compact} to roundoff\rev{, and its fourth-order joint cumulants equal the complete-resetting values multiplied by $1/(1-a^{4})$, as required by the renewal decomposition of Sec.~\ref{sec:partial}}.
The same solution supplies $\langle\br\rangle$, $\langle r_ir_j\rangle$, and $\langle\br^{4}\rangle$ for $\mu_4$ and $\mathcal{K}^{\rm st}$ in Eq.~\eqref{eq:kurtosis}, which reproduces Eqs.~\eqref{eq:K_passive_partial},
\eqref{eq:K_ballistic_partial}, and, at $a=0$, Eq.~\eqref{eq:K_straight} and the
circling limit $D=D_r=0$, $u_{0z}=0$,
$\mathcal{K}^{\rm st}=(7r^{2}-2\omega^{2})/(5r^{2}+14\omega^{2})$.

At $a=0$ the closed forms used as checks follow from averages over the age density $re^{-r\rev{\tau}}$ of the time since the last reset, with $\langle \rev{\tau}^{n}\rangle=n!/r^{n}$.
For a straight run with translational noise, the displacement at age $\rev{\tau}$ is Gaussian with mean $v_0\rev{\tau}\hat{\mathbf{z}}$ and variance $2D\rev{\tau}$ per component; for a Gaussian vector $\bm{\mu}+\bm{G}$ with $\langle G_iG_j\rangle=\sigma^{2}\delta_{ij}$ one has $\langle|\bm{\mu}+\bm{G}|^{4}\rangle=\mu^{4}+10\mu^{2}\sigma^{2}+15\sigma^{4}$, so
\begin{align*}
\langle|\br|^{4}\rangle&=(v_0\rev{\tau})^{4}+10(v_0\rev{\tau})^{2}(2D\rev{\tau})+15(2D\rev{\tau})^{2},\\
\langle\br^{4}\rangle_r^{\rm st}&=\frac{24v_0^{4}+120Dv_0^{2}r+120D^{2}r^{2}}{r^{4}}.
\end{align*}
With $\langle z\rangle=v_0/r$, $\langle z^{2}\rangle=2(v_0^{2}+Dr)/r^{2}$, and $\langle x^{2}\rangle=\langle y^{2}\rangle=2D/r$ in $\mu_4$, this gives Eq.~\eqref{eq:K_straight}.
\edit{\paragraph{Weak rotational noise at $u_{0z}=1$.}
To first order in $D_r$ the heading stays close to $\hat{\mathbf{z}}$.
With $\chi=u_x+iu_y$, Eq.~\eqref{eq:du} linearized about $\bu=\hat{\mathbf{z}}$ reads $\dot\chi=i\omega\chi+\sqrt{2D_r}\,\xi(\rev{\tau})$, where $\xi=\xi_x+i\xi_y$ has independent unit white-noise components, and $u_z=1-|\chi|^{2}/2+O(|\chi|^{4})$.
After a reset at $\rev{\tau}=0$, $\chi(\rev{\tau})=\sqrt{2D_r}\int_0^{\rev{\tau}} e^{i\omega(\rev{\tau}-s)}\xi(s)\,ds$ is a Gaussian process with $\langle|\chi(\rev{\tau})|^{2}\rangle=4D_r\rev{\tau}$, so that $\langle u_z(\rev{\tau})\rangle=1-2D_r\rev{\tau}$.
The displacement at age $\rev{\tau}$ is $\br=(x,y,z)$ with
\begin{gather*}
x+iy=v_0\Phi(\rev{\tau})+\eta_x+i\eta_y,\qquad
z=v_0\rev{\tau}+\eta_z-\tfrac{v_0}{2}q(\rev{\tau}),\\
\Phi(\rev{\tau})=\int_0^{\rev{\tau}}\chi(s)\,ds,\qquad q(\rev{\tau})=\int_0^{\rev{\tau}}|\chi(s)|^{2}ds,
\end{gather*}
where $\eta_{x,y,z}$ are independent Gaussian translational displacements of variance $2D\rev{\tau}$.
The integrated heading $\Phi$ is Gaussian with
\begin{align*}
\langle|\Phi(\rev{\tau})|^{2}\rangle&=4D_r\int_0^{\rev{\tau}}\!\!\int_0^{\rev{\tau}} e^{i\omega(s_1-s_2)}\min(s_1,s_2)\,ds_1ds_2
\\&=\frac{8D_r}{\omega^{3}}(\omega \rev{\tau}-\sin\omega \rev{\tau}),
\\
\langle q(\rev{\tau})\rangle&=2D_r\rev{\tau}^{2}.
\end{align*}
Both are $O(D_r)$; products of two of them, $|\Phi|^{4}$, and the correlation of $q$ with $\Phi$ contribute at $O(D_r^{2})$.
With $G=v_0\rev{\tau}+\eta_z$, $g_n=\langle G^{n}\rangle$, $\rho^{2}=x^{2}+y^{2}$, and $\langle\rho^{2}\rangle=v_0^{2}\langle|\Phi|^{2}\rangle+4D\rev{\tau}$, the moments at age $\rev{\tau}$ are, to $O(D_r)$,
\begin{align*}
\langle z\rangle&=v_0\rev{\tau}-\tfrac{v_0}{2}\langle q\rangle,\qquad
\langle z^{2}\rangle=g_2-v_0^{2}\rev{\tau}\langle q\rangle,\\
\langle\rho^{4}\rangle&=2(4D\rev{\tau})^{2}+16D\rev{\tau}\,v_0^{2}\langle|\Phi|^{2}\rangle,\\
\langle\rho^{2}z^{2}\rangle&=\langle\rho^{2}\rangle g_2-4Dv_0^{2}\rev{\tau}^{2}\langle q\rangle,\\
\langle z^{4}\rangle&=g_4-2v_0g_3\langle q\rangle,
\end{align*}
with $g_2=v_0^{2}\rev{\tau}^{2}+2D\rev{\tau}$, $g_3=v_0^{3}\rev{\tau}^{3}+6Dv_0\rev{\tau}^{2}$, and $g_4=v_0^{4}\rev{\tau}^{4}+12Dv_0^{2}\rev{\tau}^{3}+12D^{2}\rev{\tau}^{2}$, and $\langle\br^{4}\rangle=\langle\rho^{4}\rangle+2\langle\rho^{2}z^{2}\rangle+\langle z^{4}\rangle$.
Averaging over the age density $re^{-r\rev{\tau}}$, for instance $\int_0^\infty re^{-r\rev{\tau}}\langle|\Phi(\rev{\tau})|^{2}\rangle d\rev{\tau}=8D_r/[r(r^{2}+\omega^{2})]$, gives $\langle z\rangle^{\rm st}$, $\langle z^{2}\rangle^{\rm st}$, $\langle x^{2}\rangle^{\rm st}=\langle y^{2}\rangle^{\rm st}=\langle\rho^{2}\rangle^{\rm st}/2$, and $\langle\br^{4}\rangle_r^{\rm st}$; the mixed second moments vanish to this order.
These determine $\mu_4$ through its raw-moment form below Eq.~\eqref{eq:kurtosis}, with $\langle\br\rangle^{\rm st}=\langle z\rangle^{\rm st}\hat{\mathbf{z}}$.
Inserting these into Eq.~\eqref{eq:kurtosis} and expanding to first order in $D_r$ gives Eq.~\eqref{eq:K_straight_Dr}; its $D_r=0$ term is Eq.~\eqref{eq:K_straight}.
The slope agrees with a finite-difference derivative of the numerical solution of the moment hierarchy to relative accuracy $10^{-4}$ or better for $\epsilon$ between $0.01$ and $1$ and $\omega/r$ between $0$ and $20$.}
In the circling limit, $\br(\rev{\tau})=(v_0/\omega)(\sin\omega \rev{\tau},1-\cos\omega \rev{\tau},0)$, and the age averages of $x$, $y$, $x^{2}$, $y^{2}$, $xy$, and $|\br|^{4}$ give the circling value of $\mathcal{K}^{\rm st}$ quoted above.

\section{Steady-state position distributions}
\label{app:posdist}

\begin{figure*}
\centering
\includegraphics[width=\textwidth]{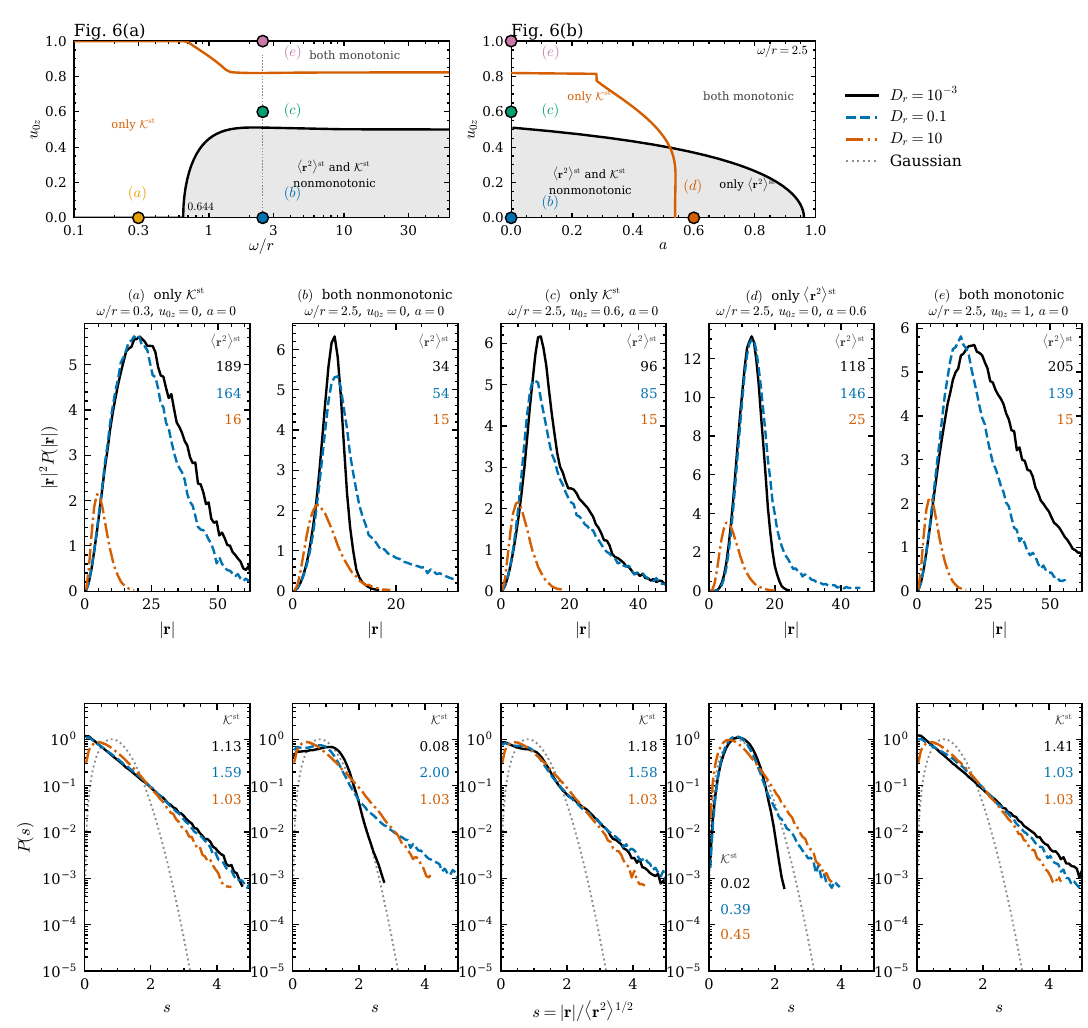}
\caption{\edit{Steady-state position distributions in the regimes of Fig.~\ref{fig:phase}, at $r=1$, $D=1$, and $v_0=10$.} \rev{The values of $\omega/r$, $u_{0z}$, and $a$ for each column are given in the column headers.} \edit{
The locators mark the sampled points on Figs.~\ref{fig:phase}(a) and~\ref{fig:phase}(b).
(a)~Only $\mathcal{K}^{\rm st}$ nonmonotonic, at weak torque; (b)~both nonmonotonic; (c)~only $\mathcal{K}^{\rm st}$; (d)~only $\langle\br^{2}\rangle^{\rm st}$; (e)~both monotonic, with parameters as labeled.
Top: $|\br|^{2}P(|\br|)$, whose area is the steady-state MSD $\langle\br^{2}\rangle^{\rm st}$.
Bottom: $P(s)$ for $s=|\br|/\langle\br^{2}\rangle^{1/2}$, with $\mathcal{K}^{\rm st}$ from the moment hierarchy; the dotted curve is the Gaussian, $P(s)=(54/\pi)^{1/2}s^{2}e^{-3s^{2}/2}$, with $\mathcal{K}^{\rm st}=0$.
The curves are $D_r=10^{-3}$, $0.1$, and $10$; histograms of $5\times10^{5}$ independent steady-state samples per curve.}}
\label{fig:posdist_regimes}
\end{figure*}

\edit{Figure~\ref{fig:posdist_regimes}} shows the steady-state position distributions behind the moments of Secs.~\ref{sec:msd} and \ref{sec:kurtosis}\edit{; its column~(b) uses} the parameters of Figs.~\ref{fig:msd} and \ref{fig:kurtosis_complete} with $u_{0z}=0$.
Under complete resetting the steady-state position is the free displacement from $(\mathbf{0},\bu_0)$ after an age distributed as $re^{-r\rev{\tau}}$.
We sample it by integrating Eqs.~\eqref{eq:eom_r} and \eqref{eq:du} from the reset state for an exponentially distributed time.
Under partial resetting the steady-state position is $\sum_{n\ge0}a^{n}\bm{\Delta}_{n}$ with independent $\bm{\Delta}_{n}$ distributed as under complete resetting (Sec.~\ref{sec:partial}), and we sum such samples.
The sample moments agree with Eqs.~\eqref{eq:MSD_st} and \eqref{eq:MSD_partial_compact} and with the hierarchy values of $\mathcal{K}^{\rm st}$ in all \edit{fifteen} cases.

\edit{The side views in Figs.~\ref{fig:msd}(c)--\ref{fig:msd}(e) use $2\times10^{6}$ independent draws of the same protocol. The curves in Fig.~\ref{fig:posdist_regimes} use the sample sizes given in its caption.}
Because
\begin{equation*}\langle\br^{2}\rangle_r^{\rm st}=\int_0^\infty|\br|^{2}P(|\br|)\,d|\br|,\end{equation*}
the area under each curve in \edit{the top row of Fig.~\ref{fig:posdist_regimes}} is the MSD; \edit{in column~(b)} \rev{it is larger at $D_r=0.1$ than at $D_r=10^{-3}$ and smaller again at $D_r=10$; the maximum itself lies at $D_r=0.33$}.

The scaled distance $s=|\br|/\langle\br^{2}\rangle^{1/2}$ has $\langle s^{4}\rangle=\langle\br^{4}\rangle/\langle\br^{2}\rangle^{2}$, so the tail of its distribution displays the fourth moment that enters $\mathcal{K}^{\rm st}$ [\edit{bottom row of Fig.~\ref{fig:posdist_regimes}}].
\edit{In column~(b), at} $D_r=10^{-3}$ the bounded circular motion makes $P(s)$ decay steeply beyond $s\approx2$, and $\mathcal{K}^{\rm st}=0.08$ is close to the Gaussian value.
At $D_r=0.1$, near the kurtosis maximum, rare long excursions extend the tail beyond $s=4$, $\mathcal{K}^{\rm st}=2.00$; samples with $s>3$ carry $91\%$ of their squared distance along the torque axis.
At $D_r=\edit{10}$ the tail is nearly exponential, $\mathcal{K}^{\rm st}=\edit{1.03}$.
\rev{For comparison, at $u_{0z}=0$,} $D_r=0.5$, and $a=0.9$ \rev{(a case not shown in Fig.~\ref{fig:posdist_regimes})} the distribution is a cloud centered at distance $|\langle\br\rangle_{r,a}^{\rm st}|=31.2$ from the origin, along the mean heading, with $\sigma_{r,a}=16.3$; $P(s)$ peaks near $s=1$, and $\mathcal{K}^{\rm st}=0.02$: the displaced cloud is close to a Gaussian with the same mean and covariance, as described in Sec.~\ref{sec:kurtosis}.

\edit{The five columns of Fig.~\ref{fig:posdist_regimes} sample one point in each regime of Fig.~\ref{fig:phase}.
Column~(a) is the weak-torque strip of Fig.~\ref{fig:phase}(a), where only $\mathcal{K}^{\rm st}$ is nonmonotonic;
columns~(b)--(e) are the four regimes of Fig.~\ref{fig:phase}(b) at $\omega/r=2.5$.
A maximum of the steady-state MSD appears as the area under $|\br|^{2}P(|\br|)$ growing and then shrinking [columns~(b) and~(d)];
a maximum of $\mathcal{K}^{\rm st}$ appears in the tails of $P(s)$ [columns~(a)--(c)].}

\clearpage
\bibliography{reference,bib_additions,motivation_bib}

\end{document}